\documentclass[11pt]{article}
    \usepackage[margin=1in]{geometry}
    \usepackage{amsmath,amssymb,amsthm}
    \usepackage[T1]{fontenc}
    \usepackage{lmodern}
    \usepackage{microtype}
    \usepackage{algorithm}
    \usepackage{algpseudocode}
    \usepackage{thmtools}
    \usepackage{thm-restate}
    \makeatletter
    \@ifundefined{newcounteralias}{}{%
      \renewcommand\thmt@autorefsetup{\@xa\def\csname\thmt@envname autorefname\@xa\endcsname\@xa{\thmt@thmname}}%
    }
    \makeatother
    \usepackage[colorlinks=true,linkcolor=blue,citecolor=blue,urlcolor=blue]{hyperref}
    \usepackage[capitalise,nameinlink]{cleveref}
    \usepackage[textsize=tiny]{todonotes}
    
    \newtheorem{theorem}{Theorem}[section]
    \newtheorem{lemma}[theorem]{Lemma}
    \newtheorem*{bipartitelemma}{Lemma~\ref{lem:bipartite} (restated)}
    \newtheoremstyle{boldcorollary}{\topsep}{\topsep}{\itshape}{}
      {\bfseries}{.}{.5em}{\thmname{#1}\thmnumber{ #2}\thmnote{ (#3)}}
    \theoremstyle{boldcorollary}
    \newtheorem{corollary}[theorem]{Corollary}
    \newtheorem*{weightedcorollary}{Corollary~\ref{cor:weighted} (precise statement)}
    \newtheorem*{maximalcorollary}{Corollary~\ref{cor:maximal} (precise statement)}
    \theoremstyle{plain}
    \newcommand{\LOCAL}{\mathsf{LOCAL}}
    \newcommand{\E}{\mathbb{E}}

    \newcommand{\costtime}{\ell\bigl((\log \ell)^2+\log \ell\,\log^*\zeta+1\bigr)}
    \DeclareMathOperator{\OPT}{OPT}
    \title{Faster Deterministic Distributed Matching:\\
    Breaking the Log-Squared Barrier}
    \author{Mohsen Ghaffari \\ {\small MIT} \\ {\small ghaffari@mit.edu} \and Christoph Grunau \\ {\small ETH Zurich} \\ {\small cgrunau@ethz.ch}}
    \date{}
    
\begin{document}
    \hypersetup{pageanchor=false}
    \pagenumbering{gobble}
    \maketitle
    \vspace{-1.5em}
    
\begin{abstract}
This paper breaks the log-squared barrier in deterministic distributed local
rounding for matching. We present a deterministic $\mathsf{LOCAL}$ algorithm for a
$(1+\varepsilon)$-approximation to maximum matching in $\widetilde
O(\log^{3/2}\Delta)$ rounds, where $\Delta$ denotes the maximum degree
and $\varepsilon$ is any positive constant. Here, slightly abusing
notation, $\widetilde O$-notation suppresses $\log\log\Delta$ and
$\log^*n$ factors, where $n$ is the number of nodes. The previous
$\widetilde O(\log^2\Delta)$ bound persisted through successive
developments of the \emph{local rounding} technique and appeared as a common
obstacle to faster deterministic distributed algorithms for central
symmetry-breaking problems. The key novelty is a scheme for placing the path
cuts of each rounding iteration such that the loss is inversely quadratic,
rather than inversely linear, in the path block length. Its analysis uses only
pairwise independence and admits efficient local derandomization.

Our faster rounding also improves the bounds for approximate and maximal
matching as a function of $n$, when combined with previously known
techniques. Combined with the ideas of Ghaffari and Grunau [STOC'23], it
gives $(1+\varepsilon)$-approximate maximum cardinality matching in
$\widetilde O((\log n)^{1.2})$ rounds, improving their $\widetilde
O((\log n)^{4/3})$ bound. Combined with the ideas of Ghaffari and Grunau
[FOCS'24], it gives maximal matching in $\widetilde O((\log n)^{1.6})$
rounds, improving their $\widetilde O((\log n)^{5/3})$ bound.
\end{abstract}
    
    \vspace{2\baselineskip}
    \begingroup
    \small
    \begin{quotation}
    \noindent\textbf{AI statement.} The key novel idea in this work was proven by GPT~6 Astra,
    in the course of a discussion about a few ideas the authors had tried before but never completed.
    The successful idea is controlling how many path cuts fall on each node, which we conceived
    while designing an earlier algorithm (Ghaffari--Su [PODC'26], rounding for blocking flows),
    but we had not made it yield a speedup. Pursuing it, Astra devised the randomized cut placement,
    its pairwise analysis, and its derandomization via the local rounding
    framework of Faour, Ghaffari, Grunau, Kuhn, and Rozho\v{n} [SODA'23].
    We have rewritten the paper nearly completely, for a human-centered exposition.
    We have additionally used GPT~5.6 Sol and Claude Fable~5.1 for reviews
    and copyediting. The authors have verified all parts
    and assume responsibility for the content.
    \end{quotation}
    \endgroup

    \clearpage
    \thispagestyle{empty}
    \setcounter{tocdepth}{2}
    \tableofcontents
    \clearpage
    \pagenumbering{arabic}
    \hypersetup{pageanchor=true}
    
    \section{Introduction}
    
    \subsection{Context}\label{sec:context}
    Deterministic distributed graph algorithms have seen substantial progress
    in recent years~\cite{rozhonghaffari20,GhaffariK21,faour2022local,ghaffarigrunau2023fasterMIS,GhaffariGrunau2024}.
    Much of this progress has been driven by \emph{local rounding}, a technique
    for gradually converting fractional solutions into integral ones through
    local coordination (indeed, the state-of-the-art deterministic complexities
    of the central symmetry-breaking problems---e.g., matching, coloring, and
    maximal independent set---all hinge on this technique).
    Yet the technique seemingly faced a log-squared
    barrier in its round complexity, which appeared to be a bottleneck for
    many of the problems in the area. In this paper, we break this barrier for
    matching (approximate and maximal). Matching is central in its
    own right, and it served as an early setting for developing local
    rounding. Here, it again provides an opportunity to advance the technique.
    
    \paragraph{The \textbf{\textsf{LOCAL}} model.}
    We work in the synchronous \(\LOCAL\) model on a graph \(G=(V,E)\)
    with \(n\) nodes and maximum degree \(\Delta\)~\cite{linial1987LOCAL}. Per round, each node
    can exchange unbounded-size messages with its neighbors and perform
    arbitrary local computation. See \Cref{sec:preliminaries} for the
    precise model.
    
    \paragraph{Historical context for the local rounding technique.}
    Early forms of local rounding appeared implicitly in the work of
    Ha\'n\'ckowiak, Karo\'nski, and Panconesi~\cite{hanckowiak01}, leading to
    the first polylogarithmic-round deterministic distributed algorithm for
    one of the area's classical symmetry-breaking problems, maximal matching.
    Nearly two decades later, Fischer~\cite{fischer2020improved} made the
    fractional-rounding perspective explicit, obtaining a
    constant-factor approximation to maximum matching in
    \(O(\log^2\Delta+\log^*n)\) rounds. The technique has since been generalized
    to matching in low-rank hypergraphs~\cite{FischerGK17},
    \((\Delta+1)\)-vertex coloring~\cite{GhaffariK21}, and subsequently to a much wider
    class of local problems, essentially those in which the randomized analyses
    require only pairwise
    independence~\cite{faour2022local,ghaffarigrunau2023fasterMIS,GhaffariGrunau2024}.
    
    \paragraph{Apparent log-squared barrier.}
    The \(\log^2\Delta\) complexity of local rounding resisted numerous improvement attempts
    and appeared as a natural barrier.
    Local rounding gradually turns fractional probabilities of randomized choices
    into integral deterministic assignments, preserving a suitable potential
    function. Each stage improves integrality by a constant factor, so rounding
    a \(1/\Delta\)-fractional solution takes \(O(\log\Delta)\) stages. The
    apparent barrier comes from the loss incurred at each stage: keeping
    the total loss constant across \(\Theta(\log\Delta)\) stages leaves an error
    budget of \(O(1/\log\Delta)\) per stage. For matching, in the usual path-chopping approach,
    cutting long paths and cycles into length-\(\ell\) pieces incurs
    \(O(1/\ell)\) loss. Hence, to meet the \(O(1/\log\Delta)\) error budget
    per stage, we seemingly need \(\ell=\Omega(\log\Delta)\). This requires
    coordination along paths of length \(\Omega(\log\Delta)\), resulting in
    \(\Omega(\log\Delta)\) rounds per stage and \(\Omega(\log^2\Delta)\)
    rounds overall.
    For local rounding more generally, the analogous apparent barrier is
    \(\log^2 d\), where the input fractional values are multiples of \(1/d\).
    
    \subsection{Our results}
    
    \paragraph{Main result.} In this paper, we show how to break the log-squared
    barrier for matching. In particular, we obtain a deterministic round complexity of
    \(\widetilde O(\log^{1.5}\Delta)\) for approximate matching.
    Formally, we prove the following statement.
    
    \begin{theorem}[\textbf{Approximate matching focused on \(\Delta\)-dependency}]\label{thm:main}
    There is a deterministic distributed algorithm in the \(\LOCAL\) model
    that, for any \(\varepsilon>0\) and any \(n\)-vertex graph of maximum
    degree \(\Delta\), computes a \((1+\varepsilon)\)-approximation to
    maximum cardinality matching with round complexity
    \[
     O_\varepsilon\!\left((\log\Delta)^{3/2}(\log\log\Delta)^2
              +\sqrt{\log\Delta}\,\log^*n\right)
     .
    \]
    The hidden dependence on \(\varepsilon\) is \(\operatorname{poly}(1/\varepsilon)\).
    \end{theorem}
    
    We present an overview of the method in \Cref{sec:main}
    and the formal proof in \Cref{sec:degree}. Our improved rounding technique leads to further improvements in other
    notable variants of matching when combined with known techniques, as we
    overview below.
    
    \paragraph{Implication 1---Approximate matching focused on \texorpdfstring{\(n\)}{n}-dependency.}
    Using our improved rounding in conjunction with the low-degree clustering
    approach of Ghaffari and Grunau~\cite{ghaffarigrunau2023fasterMIS}, we
    obtain a better \(n\)-dependency of \(\widetilde O(\log^{1.2}n)\)
    for approximate maximum matching, improving on their
    \(\widetilde O(\log^{4/3}n)\) bound.
    We restate the following corollary and give a brief proof sketch
    in \Cref{sec:vertices}.

    \begin{restatable}[Approximate matching focused on \texorpdfstring{\(n\)}{n}-dependency]{corollary}{verticescorollary}\label{cor:ptas-vertices}
    There is a deterministic distributed algorithm in the \(\LOCAL\) model
    that, for any \(\varepsilon>0\) and any \(n\)-vertex graph, computes a
    \((1+\varepsilon)\)-approximation to maximum cardinality matching with
    round complexity \(\widetilde O_\varepsilon((\log n)^{6/5})\).
    The hidden dependence on \(\varepsilon\) is \(\operatorname{poly}(1/\varepsilon)\).
    \end{restatable}
    
    \paragraph{Implication 2---Maximal matching.}
    We also obtain a deterministic maximal matching algorithm in
    \(\widetilde O(\log^{1.6}n)\) rounds, which improves on the
    \(\widetilde O(\log^{5/3}n)\) bound implied by the MIS algorithm of
    Ghaffari and Grunau~\cite{GhaffariGrunau2024} via the line graph.
    This follows from combining their recursive framework with
    a weighted generalization of our matching algorithm, which we discuss later.
    The formal version of the following statement and its proof are
    presented in \Cref{sec:maximal}.
    
    \begin{corollary}[Maximal matching]\label{cor:maximal}
    There is a deterministic distributed algorithm in the \(\LOCAL\) model
    that, for any simple \(n\)-vertex graph, computes a maximal matching
    with round complexity \(\widetilde O((\log n)^{8/5})\).
    \end{corollary}
    
    \paragraph{Implication 3---Weighted matching.}
    Our improved rounding also yields a deterministic
    \((2+\varepsilon)\)-approximation to maximum-weight matching in
    \(\widetilde O(\min\{(\log n)^{6/5},(\log\Delta)^{3/2}\})\)
    rounds, independently of the range of the edge weights. This follows
    from combining our algorithm with the weight-class and augmentation
    approach of Lotker, Patt-Shamir, and Pettie~\cite{lotkerMatchingImproved}.
    The formal version of the following statement and its proof are
    presented in \Cref{app:weighted}.
    
    \begin{corollary}[Weighted matching]\label{cor:weighted}
    There is a deterministic distributed algorithm in the \(\LOCAL\) model
    that, for any \(\varepsilon>0\) and any \(n\)-vertex graph of maximum
    degree \(\Delta\) with nonnegative edge weights, computes a
    \((2+\varepsilon)\)-approximation to maximum-weight matching with
    round complexity
    \(\widetilde O_\varepsilon(\min\{(\log n)^{6/5},(\log\Delta)^{3/2}\})\).
    The round bound is independent of the range of the edge weights.
    \end{corollary}

    \subsection{Method overview}\label{sec:main}
    
    Here we give an overview of the method leading to \Cref{thm:main}.
    We focus on its core ingredient: a constant-factor approximation to
    maximum matching in bipartite graphs with a given bipartition.
    The key improvement over prior gradual rounding methods, as outlined
    in the log-squared barrier discussion in \Cref{sec:context}, is that
    we spend only \(\widetilde O(\sqrt{\log\Delta})\) rounds per rounding
    stage while keeping the relative loss essentially \(O(1/\log\Delta)\).\footnote{This
    ignores an additional loss term that becomes significant only in the last
    \(O(\log\log\Delta)\) stages and whose sum over all stages is a small constant.}
    Next, we explain this improvement in the context of the full rounding procedure.
    
    \paragraph{1. Rounding for matching, with a pairwise potential function.}
    We start with a fractional matching \(\mathbf{x}\).
    For a reminder of basic notions such as fractional matching, see \Cref{sec:preliminaries}.
    It is well known that a simple
    \(O(\log\Delta)\)-round deterministic algorithm computes a
    constant-approximate fractional maximum matching, with each edge value
    of the form \(1/2^i\) for an integer
    \(i\in\{0,\ldots,\Theta(\log\Delta)\}\); see
    Fischer~\cite[Lemma 4.5]{fischer2020improved}.
    The challenge is turning this fractional matching into an integral one
    while retaining its size up to a constant factor.
    For that, we use a potential function inspired by pairwise analysis of
    randomized rounding:
    \[
     \Phi(\mathbf{x})=\sum_{e\in E}x_e
           -2\sum_{v\in V}\left(\sum_{e\ni v}x_e\right)^2.
    \]
    The first term measures the expected number of selected edges when each edge
    is sampled with probability \(x_e\), while the quadratic term penalizes
    pairs meeting at a vertex. To fit better with this potential function,
    we scale down the initial fractional matching by a constant factor,
    for example by dividing each \(x_e\) by eight. Then we have
    \(\Phi=\Omega(|M^*|)\), where \(M^*\) is a maximum matching of the input graph.
    
    We process the values \(q=2^{-i}\) in increasing order as \(i\) decreases
    from \(\Theta(\log\Delta)\), stopping once every positive edge value is
    at least \(\tau\), for a sufficiently small constant power of two \(\tau\).
    We call this constant fractionality.
    In each stage, we round each edge of fractional value \(q\) to either
    \(0\) or \(2q\), in such a way that we preserve \(\Phi=\Omega(|M^*|)\)
    throughout the \(\Theta(\log\Delta)\) stages.
    Let us call \(\sum_{e\ni v}x_e\) the load at \(v\).
    After each stage, we delete edges incident to vertices of load greater
    than \(1/2\). This ensures that the values \(x_e\) remain a valid
    fractional matching at the end of each stage. One can see that this
    cleanup does not decrease \(\Phi\), since the decrease in its quadratic
    penalty compensates for the deleted weight. The load bound of \(1/2\)
    leaves room for the next stage's doubling, which can increase the load
    to at most one. Next, we discuss how we decide whether to round each
    \(x_e=q\) to \(0\) or \(2q\).
    
    \paragraph{2. Setting up each stage of rounding, with path blocks.}
    Let us focus on the stage of rounding \(q\)-values to \(0\) or \(2q\).
    For simplicity, in this overview assume that every vertex has even degree
    in the graph of edges of value \(q\). Handling odd degrees adds only
    \(O(q|M^*|)\) loss per stage, whose sum over all stages is harmless;
    the formal proof includes this case.
    At each vertex, we pair its incident
    edges of value \(q\). We represent
    each pair by a separate copy of the vertex, decomposing
    these edges into even cycles. We handle short cycles directly
    and partition each long cycle into path blocks containing
    \(\Theta(\ell)\) vertices each, where \(\ell\) is the block-size parameter to be chosen.
    We can now boil down the choices to two: (A) choosing for each path block
    a cut location inside the path block, and (B) determining the round-up/down
    alternation between each two consecutive chosen cut locations.
    At each chosen cut location, we split the vertex copy into two endpoints,
    retaining its incident edges. The resulting paths between consecutive
    cuts are rounded alternately.
    Each path block contains \(O(\ell)\) vertices, and each path between
    consecutive cuts has \(O(\ell)\) edges, so coordination within each takes \(O(\ell)\)
    rounds. But how do we determine the cut locations and the rounding
    alternations?
    
    \paragraph{3. Separating the rounding choice from the cut choices.}
    By examining the effects of these two choices, we see that the cut
    placements are critical: for any given placements, we can choose the
    rounding alternations to make the linear contribution nonnegative.
    Let \(x'\) be the values after
    rounding, before cleanup, and let
    \(\delta_v=\sum_{e\ni v}(x'_e-x_e)\)
    be the resulting load change. We expand the potential to obtain
    \[
     \Phi(x')-\Phi(x)
     =\underbrace{\sum_{e=uv}\left(1-4\sum_{f\ni u}x_f-4\sum_{f\ni v}x_f\right)
                      (x'_e-x_e)}_{\text{linear contribution}}
      -\underbrace{2\sum_v\delta_v^2}_{\text{quadratic loss}}.
    \]
    For any fixed cuts, we can make the linear contribution nonnegative:
    on each path, we either round odd-position edges up and even-position
    edges down, or do the reverse. The two vectors of changes are negatives
    of one another, so their linear contributions are opposite numbers.
    We choose the nonnegative one. At every interior copy, the \(+q\)
    and \(-q\) changes cancel. Thus only cuts
    change loads, and the problem boils down to placing cuts that keep
    \(\sum_v\delta_v^2\) small.
    
    \paragraph{4. Cut placement---randomized algorithm.}
    
    Here is a natural randomized idea for the cut placement that yields a
    small \(\sum_v\delta_v^2\) loss (we will later derandomize this):
    We place the cut of each path block uniformly at random at one of its
    \(\Theta(\ell)\) locations (i.e., vertex copies in the path block),
    independently across different path blocks. Let us analyze the expected loss.
    Let \(d_v\) count the edges of value
    \(q\) incident to \(v\), and let \(k_v\) count cuts at its copies.
    A cut contributes at most \(2q\) in absolute value to the load change.
    Therefore, regardless of the subsequent alternating choices,
    \[
     2\sum_v\delta_v^2\le8q^2\sum_v k_v^2.
    \]
    Let us define \(F:=8q^2\sum_v k_v^2\); we call this the
    cut cost bound for the given cuts. As argued above, by choosing the
    good alternation choices and performing cleanup, we ensure that
    \(\Phi\) decreases by at most \(F\). We now argue that
    \[
     \E[F]
     =O\!\left(|M^*|\left(\frac1{\ell^2}+q\right)\right).
    \]
    This is roughly because each path block chooses only one cut, and each of
    its copies is selected with probability \(O(1/\ell)\). Pairwise
    independence between path blocks gives
    \(\E[k_v^2]=O(d_v^2/\ell^2+d_v/\ell)\). This bound also holds
    when several copies of \(v\) occur in the same path block: at most one
    of them can be selected. Substituting this bound into \(F\) and
    using \(qd_v\le\sum_{e\ni v}x_e\),
    \(q\sum_v d_v\le2\sum_e x_e\), and \(\ell\ge1\), we obtain
    \begin{align*}
     \E[F]
     &=8q^2\sum_v\E[k_v^2]
     =O\!\left(\frac{q^2}{\ell^2}\sum_v d_v^2
                 +\frac{q^2}{\ell}\sum_v d_v\right)
     =O\!\left(\frac1{\ell^2}\sum_v\left(\sum_{e\ni v}x_e\right)^2
                 +q\sum_e x_e\right)\\
     &=O\!\left(\left(\frac1{\ell^2}+q\right)\sum_e x_e\right)
     =O\!\left(|M^*|\left(\frac1{\ell^2}+q\right)\right).
    \end{align*}
    The second line first uses \(\sum_{e\ni v}x_e\le1/2\) at the start of the stage,
    which gives \(\sum_v(\sum_{e\ni v}x_e)^2\le\sum_e x_e\).
    Since the endpoints of a maximum matching cover every edge and each vertex
    has load at most \(1/2\), we have
    \(\sum_e x_e\le\frac12|V(M^*)|=|M^*|\).
    
    The crucial point is that the main relative loss term is
    \(O(1/\ell^2)\), as opposed to \(O(1/\ell)\) in the older rounding
    approach~\cite{fischer2020improved}. This is in addition to the
    harmless \(O(q)\) relative loss term, which sums to \(O(\tau)\) as
    \(q=2^{-i}\) increases geometrically from \(\Theta(1/\Delta)\)
    toward \(\tau\), where \(\tau\) is a small constant at which we
    stop rounding. Thus the total expected relative loss over all
    \(\Theta(\log\Delta)\) stages of rounding is
    \(O(\log\Delta/\ell^2+\tau)\).
    By choosing \(\ell\) to be a sufficiently large constant times
    \(\sqrt{\log\Delta}\) and \(\tau\) a sufficiently small constant,
    we keep the overall expected relative loss a small constant. This allows
    us to reach constant fractionality, after which we can finish the problem
    with basic symmetry-breaking rules.
    
    \paragraph{5. Cut placement---deterministic algorithm.}
    The key remaining obstacle is that the above cut placement was randomized:
    we need a deterministic algorithm. Fortunately, the analysis above used
    only pairwise independence, and the approach fits perfectly with the
    pairwise derandomization of Faour et al.~\cite{faour2022local}.
    Let us elaborate: for each path block \(B\), let us introduce a variable \(s_B\), whose possible
    values are its candidate cut locations. Let \(s\) denote the collection
    of cut choices \(s_B\), one for each block \(B\). We define
    \[
     I_{B,v}(s_B)=
     \begin{cases}
      1,&\text{if the chosen location is a copy of }v,\\
      0,&\text{otherwise}.
     \end{cases}
    \]
    Since \(k_v=\sum_B I_{B,v}(s_B)\) and each block chooses exactly one
    cut, the cut cost has the following expansion, where \(b\) is the number
    of path blocks:
    \[
     \frac{F(s)}{8q^2}
     =b+2\sum_{B<C}\sum_v I_{B,v}(s_B)I_{C,v}(s_C).
    \]
    Here \(B<C\) enumerates unordered pairs of distinct path blocks. Every
    nonconstant term is a nonnegative cost depending on two path block
    choices. We can apply the local rounding framework of Faour et
    al.~\cite{faour2022local} to select one cut location \(s_B\) per path block so that
    \(F(s)\le2\E[F]\). Afterward, greedily choosing the rounding
    alternation within each path piece and performing cleanup gives the
    overall deterministic rounding for each stage.
    
    Let us now explain the round complexity of this derandomization. We consider the
    graph whose vertices are path blocks, with two path blocks adjacent
    when they contain copies of a common original vertex. Given a proper
    coloring of this graph with \(\zeta\) colors, the procedure takes
    \(O((\log\ell)^2+\log\ell\,\log^*\zeta)\)
    rounds. Since \(\ell=\Theta(\sqrt{\log\Delta})\), this is
    \(O((\log\log\Delta)^2+\log\log\Delta\,\log^*\zeta)\).
    The reason for this small bound is that each path block has only
    \(\Theta(\ell)\) possible cuts, each initially assigned probability
    \(\Theta(1/\ell)=\Theta(1/\sqrt{\log\Delta})\).
    Rounding these probabilities to an integral choice requires only
    \(O(\log\ell)=O(\log\log\Delta)\) stages, each taking
    \(O(\log\ell)\) rounds, with an additional coloring overhead captured
    by the \(\log^*\zeta\) term.
    We simulate one such round in \(O(\ell)\) network rounds:
    each path block gathers and distributes information along its path, and
    interacting path blocks exchange information through a shared original
    vertex. We prepare a suitable coloring and reuse it across rounding stages.
    
    With \(\ell=\Theta(\sqrt{\log\Delta})\), the \(O(\log\Delta)\)
    edge-rounding stages therefore take \(\widetilde O(\log^{3/2}\Delta)\)
    rounds in total. They preserve \(\Phi=\Omega(|M^*|)\), hence also
    \(\sum_e x_e=\Omega(|M^*|)\). In the end, we have a fractional matching
    with constant fractionality, so its support has constant maximum degree. We can
    simply take a maximal matching of this support, which is fast to compute
    given the bounded degree. This gives an integral matching of size
    \(\Omega(|M^*|)\).
    
    \subsection{Other related work}
    
    Throughout this related work overview, let \(\varepsilon>0\) be a positive
    constant; for simplicity, we omit the precise dependence on \(\varepsilon\).
    
    \paragraph{Deterministic algorithms.}
    Fischer's \(O(\log^2\Delta+\log^*n)\)-round constant approximation~\cite{fischer2020improved},
    combined with the approximation-improvement framework of Fischer,
    Mitrovi\'c, and Uitto~\cite{fischer2022matching}, gave a
    \((1+\varepsilon)\)-approximation to maximum cardinality matching with
    the same asymptotic dependence on \(\Delta\) and \(n\).
    Harris~\cite{harris2019distributed} obtained a
    \((1+\varepsilon)\)-approximation to maximum-weight matching in
    \(\widetilde O(\log^2\Delta+\log^*n)\) rounds, independently of the weight range.
    Before our work, the best \(n\)-dependent bounds were
    \(\widetilde O(\log^{4/3}n)\) for \((1+\varepsilon)\)-approximate
    maximum cardinality matching~\cite{ghaffarigrunau2023fasterMIS}, and
    \(\widetilde O(\log^{5/3}n)\) for maximal matching~\cite{GhaffariGrunau2024}.
    
    \paragraph{Randomized algorithms.}
    Bar-Yehuda, Censor-Hillel, Ghaffari, and Schwartzman~\cite{BarYehudaCHGS17}
    obtained \((1+\varepsilon)\)-approximate maximum cardinality matching
    in expectation, and \((2+\varepsilon)\)-approximate maximum-weight
    matching, in \(O(\log\Delta/\log\log\Delta)\) rounds.
    Harris~\cite{harris2019distributed} obtained a
    \((1+\varepsilon)\)-approximation also for weighted matching in
    \(\widetilde O(\log\Delta+(\log\log n)^2)\) rounds with high probability.
    Focusing on \(n\)-dependence, Davies-Peck~\cite{DaviesPeck26}
    obtained a \((2+\varepsilon)\)-approximation to maximum cardinality
    matching in \(O(\log n/(\log\log n)^2)\) rounds with probability \(1-o(1)\).
    For maximal matching, Barenboim, Elkin, Pettie, and
    Schneider~\cite{barenboim_symmbreaking} presented an
    \(O(\log\Delta+\operatorname{poly}(\log\log n))\)-round algorithm
    with high probability, also giving an \(O(\log n)\) bound.
    The polyloglog term depended on the deterministic algorithm used on
    the shattered components; substituting our maximal-matching algorithm
    improves this bound to
    \(O(\log\Delta)+\widetilde O((\log\log n)^{1.6})\).
    \paragraph{Lower bounds.}
    Kuhn, Moscibroda, and Wattenhofer~\cite{kuhn16_jacm} proved an
    \(\Omega(\min\{\log\Delta/\log\log\Delta,\allowbreak
    \sqrt{\log n/\log\log n}\})\) lower bound for constant-factor
    approximate matching, even for randomized algorithms.
    For maximal matching, Khoury and Schild~\cite{KhourySchild25}
    strengthened this to \(\Omega(\min\{\log\Delta,\sqrt{\log n}\})\),
    also against randomized algorithms.
    Restricted to deterministic algorithms, Balliu et al.~\cite{balliu2019LB}
    proved an \(\Omega(\min\{\Delta,\log n/\log\log n\})\) lower bound
    for maximal matching.
    
    \section{Preliminaries}\label{sec:preliminaries}
    
    \paragraph{The \textbf{\textsf{LOCAL}} model.}
    We work in the synchronous message-passing model of distributed computing,
    with unbounded messages, known as \(\LOCAL\)~\cite{linial1987LOCAL}.
    The network is an undirected graph \(G=(V,E)\) with at most \(n\) nodes
    and maximum degree at most \(\Delta\), with one processor at each node.
    Nodes have unique \(O(\log n)\)-bit identifiers and initially know only
    their neighbors in the network (and any supplied global bounds, e.g., on
    \(n\) or \(\Delta\), as specified by the algorithms).
    Per round, each node can send an unbounded-size message to its neighbors
    and perform arbitrary local computation. The complexity
    is the number of rounds until every node knows its output; for matching,
    this is its incident matching edge, if any.
    
    \paragraph{Graph Notations.}
    For a graph \(G=(V,E)\), let \(N_G(v)=\{u:uv\in E\}\) denote the
    \emph{neighborhood} of \(v\), and let \(N_G[v]=N_G(v)\cup\{v\}\) denote
    its \emph{closed neighborhood}. Let \(\deg_G(v)=|N_G(v)|\), and let \(G[U]\) denote the
    \emph{induced subgraph} on \(U\subseteq V\). We omit the subscript \(G\)
    when the graph is clear. For a matching \(M\), let \(V(M)\) denote
    its \emph{endpoints}. In the unweighted setting, let \(M^*\) be a maximum
    matching of the input graph \(G\), and let \(\OPT(H)\) denote the
    maximum matching size in any graph \(H\); thus \(\OPT(G)=|M^*|\).
    For edge weights \(w_e\ge0\), we write \(w(S)=\sum_{e\in S}w_e\)
    for an edge set \(S\), and let \(\OPT_w(H)\) denote the
    maximum matching weight in \(H\).

    A \emph{fractional matching} \(\mathbf{x}\) assigns each edge a value
    \(x_e\in[0,1]\) such that the \emph{load} \(\sum_{e\ni v}x_e\) at each
    vertex \(v\) is at most one. Its \emph{size} is \(\sum_e x_e\).
    For an integer \(d\ge1\), we call it \emph{\(1/d\)-fractional} if every
    edge value is an integer multiple of \(1/d\). Its \emph{support} is the
    graph \((V,\{e\in E:x_e>0\})\). More generally, if every positive
    value is at least \(1/d\), feasibility implies that the support has
    maximum degree at most \(d\). Thus constant fractionality gives
    constant support degree.
    
    A \emph{clustering} \(\mathcal C\) is a collection of pairwise disjoint
    nonempty vertex sets, called \emph{clusters}; it is a \emph{partition} if the
    clusters cover \(V\). The \emph{cluster degree} \(\deg_{\mathcal C}(v)\)
    of a vertex \(v\) is the number of clusters intersecting its closed
    neighborhood, i.e.,
    \(\deg_{\mathcal C}(v):=\bigl|\{C\in\mathcal C:C\cap N_G[v]\ne\varnothing\}\bigr|\).

    We use \(\widetilde O\) to suppress factors
    polynomial in \(\log\log n\) for bounds in terms of \(n\), and factors
    polynomial in \(\log\log\Delta\) and \(\log^*n\) for bounds in terms
    of \(\Delta\). The precise statements make these factors explicit.
    
    \paragraph{Fractional matching initialization.}
    The following standard algorithm (see, e.g.,
    \cite[Lemma 4.5]{fischer2020improved}) computes a constant-approximate
    fractional matching. To be mostly self-contained, we present a brief
    proof in \Cref{app:fractional-matching}.
    \begin{lemma}[Fractional matching]\label{lem:init}
    There is a deterministic \(\LOCAL\) algorithm that, in
    \(O(\log\Delta)\) rounds, computes a fractional matching
    \(\mathbf{f}\) with edge values
    \(f_e\in[1/(2\Delta),1]\) and
    \(\sum_e f_e\ge|M^*|/4\).
    \end{lemma}
    
    \paragraph{Local rounding for pairwise objectives.}
    We use the following guarantee of Faour et
    al.~\cite[Lemmas 2.4--2.5]{faour2022local}.
    \begin{lemma}[Pairwise derandomization, Faour et al.]
    \label{lem:pairwise-rounding}
    Consider a graph of variables, each with a finite set of labels and a
    probability distribution over its labels. Let \(p\) denote these
    distributions, and suppose every positive label probability is at least
    \(\lambda\in(0,1/2]\). Let \(U\) and \(C\) be sums of nonnegative local utility
    and cost terms, each depending on one variable or on two adjacent
    variables. The incident terms and initial distributions are locally
    known. Let \(U(p)\) and \(C(p)\) denote their expectations under
    independent label choices.
    Given a proper \(\zeta\)-coloring, if
    \(U(p)-C(p)\ge\tfrac12 U(p)\), there is a deterministic \(\LOCAL\)
    algorithm that chooses one label per variable, using only labels of
    positive initial probability, and returns an assignment \(s\) with
    \[
     U(s)-C(s)\ge0.9\,(U(p)-C(p))
    \]
    in
    \[
     O\!\left(\log^2\frac1\lambda
     +\log\frac1\lambda\,\log^*\zeta\right)
    \]
    rounds on the variable graph.
    \end{lemma}
    
    \section{Approximate Matching}\label{sec:degree}

    This section proves \Cref{thm:main}. Its core ingredient is the following
    constant-approximation algorithm for bipartite graphs.
    
    \begin{lemma}[Constant-approximate bipartite matching]\label{lem:bipartite}
    Let \(G=(A\mathbin{\dot\cup}B,E)\) be a simple bipartite graph
    with supplied bipartition, at most \(n\) nodes, and maximum degree at most \(\Delta\).
    There is a deterministic \(\LOCAL\) algorithm computing a matching \(M\)
    with \(|M|\ge c\,\OPT(G)\), for an absolute constant \(c>0\), in
    \[
     O\!\left((\log\Delta)^{3/2}(\log\log\Delta)^2
              +\sqrt{\log\Delta}\,\log^*n\right)
     \quad\text{rounds}.
    \]
    The parameters \(n\) and \(\Delta\) are given to all nodes, and the
    runtime is a function of these upper bounds.
    \end{lemma}
    
    \paragraph{Roadmap.}
    We presented a proof outline for \Cref{lem:bipartite} in
    \Cref{sec:main}; we make it formal here. Concretely, in
    \Cref{sec:setup}, we describe the precise potential function, the stages
    of rounding, and the path blocks used in each stage. In \Cref{sec:spread-cuts}, we
    analyze randomized cut placement and derandomize it using local rounding.
    In \Cref{sec:rounding-level}, we combine the cut choices with alternating
    rounding and bound the potential loss of one stage. In
    \Cref{sec:assembly}, we combine the stages and extract an integral
    matching to prove \Cref{lem:bipartite}. Finally, in
    \Cref{sec:main-wrapup}, we prove \Cref{thm:main} using
    \Cref{lem:bipartite} and known reductions and approximation boosting.

    \subsection{Fractional matching and the setup for each rounding stage}\label{sec:setup}
    
    As we overview in \Cref{sec:main}, we work with the following potential
    function for the maintained (fractional) matching \(\mathbf{x}\)
    (motivated by pairwise analysis of randomized rounding):
    \[
     c_v=\sum_{e\ni v}x_e,\qquad W=\sum_e x_e,\qquad
     Q=2\sum_v c_v^2,\qquad \Phi(\mathbf{x})=W-Q.
    \]
    We call \(c_v\) the \emph{load at vertex \(v\)}, \(W\) is the total edge weight,
    and we call \(Q\) the \emph{quadratic penalty}. Our goal is to preserve
    \(\Phi=\Omega(|M^*|)\) while rounding the edge values.
    
    \paragraph{Initialization, with a fractional matching.}
    We can easily compute in \(O(\log\Delta)\) rounds a fractional matching
    \(\mathbf{x}\) with \(\Phi(\mathbf{x})=\Omega(|M^*|)\).
    For that, we apply \Cref{lem:init} to obtain a fractional matching \(\mathbf{f}\)
    and round each \(f_e\) down by at most a factor of two to the largest
    power of two not exceeding it. This loses at most a factor of two in
    total weight. We then divide
    each rounded value by eight to obtain \(x_e\). This gives values
    \(x_e\in[1/(32\Delta),1/8]\) that are powers of two, loads
    \(c_v\le1/8\), and \(W\ge|M^*|/64\). Moreover,
    \(Q=2\sum_v c_v^2\le\frac14\sum_v c_v=W/2\), so
    \(\Phi\ge W/2\ge|M^*|/128\). Thus rounding down and scaling give the
    initial potential and load bounds needed for rounding.
    
    \paragraph{Gradual rounding, and the degree-two virtual graph in each rounding stage.}
    We process the edge values \(q=2^{-i}\) gradually, for decreasing \(i\). In each
    stage, we round edges of value \(q\) to \(0\) or \(2q\). We stop once
    every positive edge value is at least a sufficiently small constant
    \(\tau\).
    
    At a fixed level, let \(E_q=\{e:x_e=q\}\) and \(d_v=\deg_{E_q}(v)\).
    We pair incident edges of \(E_q\) at each vertex, leaving at most one unpaired.
    We replace \(v\) by one copy per pair or singleton.
    Each edge of \(E_q\) connects its two assigned endpoint copies.
    The resulting graph \(H\) consists of paths and even cycles: it has maximum
    degree two and inherits the bipartition.
    There are \(\lceil d_v/2\rceil\le d_v\) copies when \(d_v>0\), and exactly
    \[
     r_v=d_v\bmod2\in\{0,1\}
    \]
    true path endpoints at \(v\).
    One round on \(H\) costs one physical round.
    A virtual path or block may contain several copies of the same physical
    vertex; no argument below assumes otherwise.
    
    \paragraph{Partitioning long paths and cycles into blocks of \(\Theta(\ell)\) vertices.}
    Fix an integer block-size parameter \(\ell\ge2\), to be chosen later.
    To enable fast coordination for our rounding, we partition long paths
    and cycles of \(H\) into blocks containing
    \(\Theta(\ell)\) vertices each. This can be done in \(O(\ell\log^*n)\) rounds
    using standard methods, as summarized in the lemma statement below.
    For self-containedness, we give
    the proof in \Cref{app:missing-details}.
    
    \begin{lemma}[Short blocks]\label{lem:blocks}
    The paths and cycles of \(H\) with at least \(\ell\) vertices can each
    be partitioned into connected vertex-disjoint blocks \(B\)
    with \(\ell\le |B|\le65\ell+1\).
    For each block, one node in the block is designated as its \emph{block leader}.
    The construction takes
    \(O(\ell\log^*n)\) physical \(\LOCAL\) rounds. If a proper coloring
    with \(\zeta\) colors is supplied that distinguishes copies at
    \(H\)-distance at most \(64\ell\), the construction instead takes
    \(O(\ell(1+\log^*\zeta))\) rounds.
    \end{lemma}
    
    \paragraph{Slight optimization, via precomputed colors.}
    Applying the above construction in each of the \(O(\log\Delta)\)
    rounding stages would incur the \(\log^*n\) overhead each time.
    With \(\ell=\Theta(\sqrt{\log\Delta})\), this would contribute
    \(O(\log^{3/2}\Delta\,\log^*n)\) rounds overall.
    With a small optimization, we reduce this contribution to
    \(O(\sqrt{\log\Delta}\,\log^*n)\): we compute a coloring of
    \(L(G)^{R+1}\) once initially and reuse it throughout the stages,
    both for the block partitions and for the later derandomization.
    Here \(L(G)\) is the line graph, whose vertices are the edges of \(G\),
    with adjacency when two edges share an endpoint, and \(R=\Theta(\ell)\).
    Concretely, we want a coloring with \(\Delta^{O(\ell)}\) colors that
    distinguishes vertex copies whose original vertices are within
    distance \(R\). This coloring is independent of the blocks and supports
    symmetry breaking inside and among them.
    \begin{lemma}[Coloring a power of line graph]\label{lem:colors}
    Fix an integer \(\ell\ge2\) and put \(R=256\ell\). A proper coloring
    of \(L(G)^{R+1}\) with \(\Delta^{O(\ell)}\) colors can be computed
    in \(O(\ell\log^*n)\) deterministic \(\LOCAL\) rounds.
    One round on this power graph can be simulated in \(O(\ell)\)
    rounds on \(G\).
    It also gives a coloring of the vertex copies with
    \(\zeta=\Delta^{O(\ell)}\) colors that distinguishes copies whose
    original vertices are at distance at most \(R\).
    Assign each vertex copy a distinct incident edge and color it by that
    edge's color together with a bit identifying its endpoint.
    Any auxiliary graph on these copies with communication routes of length
    \(O(\ell)\) can be simulated in \(O(\ell)\) network rounds per round.
    \end{lemma}
    
    The computation of this coloring is standard;
    we defer the details to \Cref{app:missing-details}.
    
    \subsection{Cut placement---randomized and derandomized}
    \label{sec:spread-cuts}
    
    \paragraph{One cut for each path block, and the round up/down alternation choices.}
    As outlined in \Cref{sec:main}, we use the blocks of \Cref{lem:blocks}
    to cut the long paths and cycles of \(H\) into short paths on which we
    can round alternately. For that, we select one vertex copy in each block
    as its cut location and split each selected degree-two copy into two
    endpoints. The blocks let us coordinate the choice of good cut locations.
    The paths on which we round are determined by these cuts and need not
    coincide with the blocks. Note that the resulting paths have \(O(\ell)\)
    edges, since each lies within at most two consecutive blocks.
    Short components excluded from the
    block construction need no cuts and can be rounded directly.
    On each resulting path, we will round edges alternately up to \(2q\)
    and down to zero. Thus we have two choices to make: (1) where to place
    the cut within each block, and (2) which of the two round-up/down
    alternations to use on each resulting path.
    
    \paragraph{The potential loss from the cut placement and rounding alternations.}
    Let \(\mathbf{x}\) be the fractional matching at the start of the stage,
    and let \(\mathbf{x}'\) be the assignment after rounding, before
    cleanup. We write
    \[
     \delta_v=\sum_{e\ni v}(x'_e-x_e)
    \]
    for the change in load at vertex \(v\). Expanding the squares in
    \(\Phi(\mathbf{x})=\sum_e x_e-2\sum_v c_v^2\), as in \Cref{sec:main}, gives
    \begin{equation}
     \Phi(\mathbf{x}')-\Phi(\mathbf{x})
     =\underbrace{\sum_{e=uv}(1-4c_u-4c_v)(x'_e-x_e)}_{\text{linear contribution}}
      -\underbrace{2\sum_v\delta_v^2}_{\text{quadratic loss}}.
     \label{eq:stage-potential-change}
    \end{equation}
    For any fixed cut locations, we can choose the alternation on each path
    to make the linear contribution nonnegative; we describe this choice
    in \Cref{sec:rounding-level}. The more serious part is the quadratic
    loss, which is governed by the cut placements; we focus on that now.
    
    \paragraph{The cost of a cut placement.}
    For any choice of cut locations, let \(k_v\) denote the number of copies
    of vertex \(v\) in the virtual graph \(H\) that are chosen as cut
    locations in their respective blocks. Moreover, define
    \(r_v=d_v\bmod2\in\{0,1\}\) to be the number of copies of \(v\) that
    are endpoints of paths in \(H\) before we place any cuts.
    We define the \emph{cut cost} to be
    \begin{equation}
     F:=2q^2\sum_v(2k_v+r_v)^2.
     \label{eq:cut-cost}
    \end{equation}
    This cost depends only on the cut locations, independently of the
    rounding alternations. We can upper bound the quadratic loss
    \(2\sum_v\delta_v^2\) by \(F\). In particular,
    \(|\delta_v|\le q(2k_v+r_v)\), because the load changes cancel at each
    uncut degree-two copy of \(v\), each copy chosen as a cut location
    changes the load at \(v\) by at most \(2q\) in absolute value, and each
    original path endpoint at \(v\) changes its load by at most \(q\).
    Hence, \(2\sum_v\delta_v^2\le F\) for any choice of alternations. Choosing
    the alternations to make the linear contribution nonnegative will then give
    \(\Phi(\mathbf{x}')-\Phi(\mathbf{x})\ge-F\).
    Hence, to measure the quality of a cut placement, it suffices to
    understand its cut cost bound \(F=2q^2\sum_v(2k_v+r_v)^2\).
    
    \paragraph{Randomized placement of path cuts.}
    Next, we consider the natural randomized placement of the cuts and
    analyze its cost using only pairwise independence. Later, we will derandomize this.
    
    \begin{lemma}[Randomized placement of path cuts]\label{lem:random-cuts}
    For any nonnegative edge assignment \(x\), any active value \(q>0\),
    and the virtual graph and blocks above, choosing the cut location of
    each path block uniformly at random, with pairwise independence between
    blocks, gives expected cut cost
    \(\E[F]\le 4Q/\ell^2+36qW\).
    \end{lemma}
    
    \begin{proof}[Proof of \Cref{lem:random-cuts}]
    Let \(I_{B,v}\) indicate that block \(B\) selects a copy
    of \(v\). It is a single indicator variable even if \(B\) contains
    several such copies, because a block selects only one cut. In that case
    \(\E[I_{B,v}]\) is the fraction of the block's copies created by \(v\).
    Thus repeated copies affect this marginal probability but introduce no
    within-block cross terms. Since \(k_v=\sum_B I_{B,v}\), we have
    \[
     \mu_v:=\E[k_v]=\sum_B\E[I_{B,v}]\le d_v/\ell.
    \]
    For distinct blocks, pairwise independence gives
    \(\E[I_{B,v}I_{C,v}]=\E[I_{B,v}]\E[I_{C,v}]\). Moreover,
    \[
     2\sum_{B<C}\E[I_{B,v}]\E[I_{C,v}]
     =\left(\sum_B\E[I_{B,v}]\right)^2
       -\sum_B\E[I_{B,v}]^2
     \le\mu_v^2.
    \]
    Therefore
    \[
     \E[k_v^2]
     =\mu_v+2\sum_{B<C}\E[I_{B,v}]\,\E[I_{C,v}]
     \le\mu_v^2+\mu_v.
    \]
    Since \(r_v\) is fixed and not random, expanding the square gives
    \[
     \E[(2k_v+r_v)^2]
     =4\E[k_v^2]+4r_v\E[k_v]+r_v^2
     \le\frac{4d_v^2}{\ell^2}
       +\frac{4d_v}{\ell}+\frac{4r_vd_v}{\ell}+r_v^2.
    \]
    The first term, after multiplication by \(2q^2\) and summation over
    \(v\), is at most \(4Q/\ell^2\), because \(qd_v\le c_v\).
    Since \(\ell\ge1\), \(r_v\in\{0,1\}\), and \(r_v\le d_v\), the
    remaining three terms sum to at most \(9d_v\). Their total contribution is
    at most
    \[
     18q^2\sum_vd_v=36q^2|E_q|\le36qW.
    \]
    Consequently,
    \[
     \E[F]\le \frac{4Q}{\ell^2}+36qW.
    \]
    \end{proof}
    
    \paragraph{Derandomizing the placement of path cuts.}
    Next, we show that we can derandomize the above placement and obtain
    a deterministic distributed algorithm that computes a cut placement
    with the same asymptotic cost bound in roughly \(\widetilde O(\ell)\)
    rounds, using the local rounding technique of Faour et
    al.~\cite{faour2022local}:
    
    \begin{lemma}[Deterministic placement of path cuts]\label{lem:cuts}
    Under the hypotheses and notation of \Cref{lem:random-cuts}, deterministic
    cuts can be computed satisfying
    \begin{equation}
     F\le\frac{8Q}{\ell^2}+72qW.
     \label{eq:cut-bound}
    \end{equation}
    With the reusable colors of \Cref{lem:colors}, this takes \(O(\costtime)\)
    rounds.
    \end{lemma}
    
    \begin{proof}[Proof of \Cref{lem:cuts}]
    We create a variable for each block, with its vertices as labels.
    We form a graph on the blocks, joining two blocks when they contain
    copies of a common original vertex. We simulate each variable at the
    original vertex to which its block leader belongs.
    For a cut assignment \(s\), let \(I_{B,v}(s)\) indicate whether the cut
    selected in block \(B\) is a copy of \(v\). We suppress the argument
    \(s\) in the expansion below.
    The objective has the explicit nonnegative expansion
    \begin{equation}
     \frac F{2q^2}
     =\sum_v r_v
     +\sum_B\sum_v(4+4r_v)I_{B,v}
     +8\sum_{B<C}\sum_v I_{B,v}I_{C,v}.
     \label{eq:cut-expansion}
    \end{equation}
    Here \(B<C\) merely enumerates unordered distinct pairs.
    Let \(p\) assign each block's labels the uniform distribution, and put
    \(m=65\ell+1\). Every positive label probability is at least \(1/m\).
    Multiplying this expansion by \(2q^2\) expresses \(F\) as a sum of
    constant terms and terms depending on the choice in one or two blocks.
    Under independent label choices with distributions \(p\), the expected
    value of this sum is \(\E[F]\), as analyzed in \Cref{lem:random-cuts}
    using only pairwise independence.
    
    We invoke the derandomization of Faour et al.~\cite{faour2022local},
    as restated in \Cref{lem:pairwise-rounding}.
    Let us comment that a cost depending on just one block fits the pairwise
    framework by pairing that block with an auxiliary variable whose label
    is fixed. We simulate this variable at the same original vertex as the
    block's variable and give
    it a separate color tag, so this adds no asymptotic round overhead.
    
    We set \(F_0=2q^2\sum_v r_v\) and \(C=F-F_0\). For each cost term
    \(C_t\) depending on the choice in one or two blocks, we introduce a utility function
    \(U_t(s)=2\E[C_t]\), independent of the chosen labels. We compute these
    quantities locally; their sum is the constant
    \(U(s)=2\E[C]\) for every assignment \(s\). Hence
    \[
     U(p)-C(p)=2\E[C]-\E[C]=\tfrac12U(p).
    \]
    Taking \(\lambda=1/m\in(0,1/2]\), since \(m=65\ell+1\) and
    \(\ell\ge2\), the rounding guarantee
    gives
    \[
     2\E[C]-C(s)\ge0.9\,(2\E[C]-\E[C]),
    \]
    and therefore
    \[
     F(s)=F_0+C(s)
     \le F_0+1.1\E[C]
     \le2F_0+2\E[C]
     =2\E[F].
    \]
    Combining this with \Cref{lem:random-cuts} proves
    \eqref{eq:cut-bound}. The rounding takes
    \(O(\log^2m+\log m\,\log^*\zeta)\) rounds on the graph on blocks.
    
    We implement this algorithm as follows. The graph on blocks has degree
    \(O(\ell\Delta)\), since each block contains \(O(\ell)\) copies and
    each original vertex has at most \(\Delta\) copies. We route messages
    between the original vertices simulating two adjacent blocks through
    an original vertex with copies in both blocks. Each route has length
    at most \(130\ell<R\), so the reusable colors of \Cref{lem:colors}
    give the block leaders different colors.
    
    Each original vertex \(v\) knows which blocks contain its copies.
    For each possible choice of a cut location in one such block or in
    two such blocks, we compute the corresponding contribution of \(v\)
    to \eqref{eq:cut-expansion}. We send these contributions to the
    original vertices simulating the corresponding blocks, where we sum
    the contributions from different original vertices to obtain the cost
    of each choice. We then compute the expectations defining the utility
    functions from these costs and the uniform label distributions.
    We perform all these computations and exchanges in \(O(\ell)\) rounds,
    using unbounded messages to send all contributions concurrently.
    We also simulate each round on the graph on blocks in \(O(\ell)\)
    rounds on \(G\). Multiplying by the number of rounding rounds proves
    the claimed bound.
    \end{proof}
    
    \subsection{Completing each rounding stage, and its potential loss analysis}
    \label{sec:rounding-level}
    
    \paragraph{Choosing the round up/down alternations.}
    So far, we have discussed how to compute a placement of cuts with a
    small cost \(F\). We now explain how, for this cut placement---or indeed
    any cut placement---we choose the round-up/down alternation on each
    resulting path so that the potential loss is bounded by \(F\).
    
    \begin{lemma}[One rounding stage]\label{lem:level}
    Given a fractional matching \(x\) with loads at most \(1/2\), a value
    \(q>0\), and one cut location in each block, let \(F\) be the cut cost
    defined in \eqref{eq:cut-cost}. There is a deterministic \(\LOCAL\)
    procedure taking \(O(\ell)\) physical rounds that produces a
    fractional matching \(\mathbf{x}'\) with loads at most one, changes each
    edge with \(x_e=q\) to either \(0\) or \(2q\), leaves every other edge
    unchanged, and satisfies
    \[
     \Phi(\mathbf{x}')\ge\Phi(\mathbf{x})-F.
    \]
    Intermediate loads are at most one, so every assignment is a fractional
    matching.
    \end{lemma}
    
    \begin{proof}[Proof of \Cref{lem:level}]
    Given \(H\), its blocks, and their cut locations, we split each selected degree-two copy into its
    two incident endpoints; a selected degree-one copy needs no change.
    Only virtual topology changes: every active edge still occurs exactly once.
    We give split endpoints distinct tags using their incident edges.
    All remaining paths have \(O(\ell)\) edges.
    The argument below works for any such cut locations.
    
    For each path \(P\) and edge \(e\in P\), let
    \(z_e^P=x'_e-x_e\) denote the change in the edge value during
    rounding, before cleanup. We have two choices for these changes along
    the path: \((+q,-q,+q,\ldots)\) or \((-q,+q,-q,\ldots)\).
    We gather the path and the pre-stage loads of all original vertices
    represented on it, and choose the
    alternation so that
    \begin{equation}
     \sum_{e=uv\in P}(1-4c_u-4c_v)z^P_e\ge0.
     \label{eq:gradient}
    \end{equation}
    One of the two signs satisfies this inequality.
    We use identifiers to make all traversal and equality choices deterministic.
    For each uncut short cycle, we use either alternating assignment.
    Such a cycle is even; at each copy the two incident changes cancel,
    so its changes in \(W\) and all physical loads are zero.
    We perform all these updates simultaneously, using the same pre-stage loads.
    We call the resulting assignment \(\mathbf{x}'\), as in \Cref{sec:spread-cuts}. Every active edge becomes
    zero or \(2q\), and all other weights remain unchanged. Since no weight
    increases by more than a factor of two, every intermediate load is at
    most one.
    
    Recall that \(\delta_v=\sum_{e\ni v}(x'_e-x_e)\) is the load change at \(v\).
    Each uncut degree-two copy contributes zero load change.
    Each true endpoint contributes at most \(q\) in absolute value,
    and a split copy contributes at most \(2q\).
    These statements remain true for repeated appearances of the same
    physical vertex. Thus, \(|\delta_v|\le q(2k_v+r_v)\) and
    \(2\sum_v\delta_v^2\le F\).
    Using \eqref{eq:stage-potential-change}, we obtain
    \(\Phi(\mathbf{x}')-\Phi(\mathbf{x})\ge-F\).
    The linear term in \eqref{eq:stage-potential-change} is nonnegative by \eqref{eq:gradient}, summed over
    edge-disjoint paths, and is zero on the uncut cycles.
    Gathering and rounding the short paths costs \(O(\ell)\) rounds,
    proving the runtime.
    \end{proof}
    
    \paragraph{Cleanup.}
    The rounding of \Cref{lem:level} can increase loads to one. To restore
    the load bound of \(1/2\) before the next stage, we set the value of every
    edge incident to a vertex whose load exceeds \(1/2\) to zero. The following lemma
    shows that we can perform this cleanup without decreasing the potential.
    
    \begin{lemma}[Cleanup]\label{lem:cleanup}
    Let \(\mathbf{x}'\) be a nonnegative edge assignment. By setting the value
    of every edge incident to a vertex of load greater than \(1/2\) to zero, we obtain an
    assignment \(\mathbf{x}''\) with loads at most \(1/2\) and
    \(\Phi(\mathbf{x}'')\ge\Phi(\mathbf{x}')\).
    We can perform this cleanup in \(O(1)\) rounds.
    \end{lemma}
    
    \begin{proof}
    We write \(c_v(\mathbf{x}')\) for the load at \(v\) before cleanup and set
    \(S=\{v:c_v(\mathbf{x}')>1/2\}\). Let \(D\) be the total decrease in edge
    values. Since every edge whose value changes has an endpoint in \(S\),
    we have \(D\le\sum_{v\in S}c_v(\mathbf{x}')\). We reduce the load of
    every vertex in \(S\) to zero, and no other load increases. Thus
    \[
     \Phi(\mathbf{x}'')-\Phi(\mathbf{x}')
     =Q(\mathbf{x}')-Q(\mathbf{x}'')-D
     \ge\sum_{v\in S}\bigl(2c_v(\mathbf{x}')^2-c_v(\mathbf{x}')\bigr)\ge0.
    \]
    The surviving loads are at most \(1/2\).
    Each vertex determines whether it belongs to \(S\) and informs its
    neighbors, so we perform cleanup in \(O(1)\) rounds.
    \end{proof}

    \subsection{Combining the rounding stages and proving \texorpdfstring{\Cref{lem:bipartite}}{Lemma 3.1}}\label{sec:assembly}
    
    \paragraph{Analyzing rounding stages together.}
    We next analyze the effect of running the above rounding procedure
    through all stages, completing the proof of \Cref{lem:bipartite}.
    For convenience, we restate the lemma here before presenting its proof.
    
    \begin{bipartitelemma}[Constant-approximate bipartite matching]
    Let \(G=(A\mathbin{\dot\cup}B,E)\) be a simple bipartite graph
    with supplied bipartition, at most \(n\) nodes, and maximum degree at most \(\Delta\).
    There is a deterministic \(\LOCAL\) algorithm computing a matching \(M\)
    with \(|M|\ge c\,\OPT(G)\), for an absolute constant \(c>0\), in
    \[
     O\!\left((\log\Delta)^{3/2}(\log\log\Delta)^2
              +\sqrt{\log\Delta}\,\log^*n\right)
     \quad\text{rounds}.
    \]
    The parameters \(n\) and \(\Delta\) are given to all nodes, and the
    runtime is a function of these upper bounds.
    \end{bipartitelemma}
    
    \begin{proof}[Proof of \Cref{lem:bipartite}]
    We set \(\tau=2^{-16}\), \(\ell=\lceil256\sqrt{\log\Delta}\rceil\),
    and \(R=256\ell\).
    We initialize the fractional matching \(\mathbf{x}\) as in
    \Cref{sec:setup}. This gives loads at
    most \(1/8\) and initial potential \(\Phi_0\ge|M^*|/128\).
    Since \Cref{lem:init} gives
    \(f_e\ge1/(2\Delta)\ge2^{-\lceil\log_2\Delta\rceil-1}\),
    rounding down to powers of two and dividing by eight makes every
    initial edge value a power of two at least \(2^{-\lceil\log_2\Delta\rceil-4}\).
    We also compute the reusable colors of \Cref{lem:colors}, with
    \(\zeta=\Delta^{O(\ell)}\) colors.
    
    \paragraph{Stages of rounding and their potential losses.}
    We run one rounding stage for each value
    \[
     q_i=2^{-i},\qquad i=\lceil\log_2\Delta\rceil+4,\lceil\log_2\Delta\rceil+3,\ldots,17.
    \]
    Thus we process the values \(q_i\) in increasing order, stopping just
    below \(\tau\). In each stage, we form the degree-two virtual graph
    \(H\) from the edges of value \(q_i\), partition its long paths and
    cycles into blocks using \Cref{lem:blocks}, and choose the cut
    locations using \Cref{lem:cuts}. We then compute the rounded
    fractional matching \(\mathbf{x}'\) using \Cref{lem:level} and
    apply \Cref{lem:cleanup} to obtain \(\mathbf{x}''\).
    We use \(\mathbf{x}''\) as \(\mathbf{x}\) for the next stage.
    There are at most \(5\log\Delta\) stages, and
    \(\sum_iq_i<\tau\).
    We fix the time allocated to each stage in advance. In particular, even
    if no edge has value \(q_i\), we let the stage run for its full allocated
    time before starting the next stage, although the assignment remains
    unchanged. Thus we need no global coordination to determine when each
    stage starts or ends.
    
    Initialization and cleanup ensure that all loads are at most \(1/2\)
    at the start of every stage. Note that \(W=\sum_e x_e\le|M^*|\) and
    \(Q=2\sum_v c_v^2\le2W\le2|M^*|\). The reason is that the endpoints of a maximum
    matching cover every edge, so
    \(W\le\sum_{v\in V(M^*)}c_v\le|M^*|\), while
    \(Q=2\sum_v c_v^2\le\sum_v c_v=2W\) because \(c_v\le1/2\),
    as also mentioned in \Cref{sec:main}.
    
    By \Cref{lem:level}, choosing the round-up/down alternations loses at
    most the cut cost \(F\), and \Cref{lem:cleanup} shows that cleanup
    does not decrease the potential. The cut placement of \Cref{lem:cuts}
    has cost \(F\le8Q/\ell^2+72q_iW\), so the potential loss in stage
    \(i\) is at most \(|M^*|(16/\ell^2+72q_i)\).
    Summing over all stages bounds the total potential loss by
    \[
     |M^*|\left(\frac{80\log\Delta}{\ell^2}+72\tau\right)
     \le|M^*|\left(\frac{80}{65536}+\frac{72}{65536}\right)
     <\frac{|M^*|}{256}.
    \]
    Since \(\Phi_0\ge|M^*|/128\), we retain
    \(\Phi\ge|M^*|/256\) after every stage.
    
    \paragraph{Extracting an integral matching from the constant-fractionality matching.}
    After the last stage, every positive edge value is at least \(\tau\),
    and the final fractional matching \(\mathbf{x}\) has total edge weight
    \(W\ge\Phi\ge|M^*|/256\).
    Let \(G'\) denote the support of this matching, i.e., the graph consisting
    of the edges with positive edge value, and let \(D=1/\tau=2^{16}\).
    Since each edge of \(G'\) has value at least \(\tau\), and every
    vertex has load at most one, \(G'\) has maximum degree at most \(D\).
    
    Using the supplied bipartition, we compute a maximal matching \(M\) in
    \(G'\) with the standard \(O(D)\)-round algorithm for bipartite graphs
    of maximum degree at most \(D\)~\cite{hanckowiak01}. Since \(D\) is a constant, this takes
    \(O(1)\) rounds.
    The endpoints \(V(M)\) cover every edge of \(G'\). Since
    \(\mathbf{x}\) is a fractional matching, we obtain
    \(|M^*|/256\le W\le\sum_{v\in V(M)}c_v\le2|M|\).
    Thus \(|M|\ge|M^*|/512\), an absolute constant-factor guarantee.
    
    \paragraph{Round complexity.}
    We initialize the fractional matching in \(O(\log\Delta)\) rounds
    and compute the reusable colors in \(O(\ell\log^*n)\) rounds.
    In each stage, we construct the blocks, choose the cuts, compute the
    round-up/down alternations, and perform cleanup in a total of
    \(O\!\left(\ell\bigl((\log\ell)^2+
                           \log\ell\,\log^*\zeta+1\bigr)\right)\)
    rounds, by \Cref{lem:blocks,lem:cuts,lem:level,lem:cleanup}.
    Here \(\zeta=\Delta^{O(\ell)}\) and
    \(\ell=\Theta(\sqrt{\log\Delta})\), so
    \(\log^*\zeta=O(\log^*\Delta)=O(\log\log\Delta)\).
    We run \(O(\log\Delta)\) stages and extract the integral matching
    in \(O(D)=O(1)\) rounds. Summing these costs gives the claimed
    \(O\!\left((\log\Delta)^{3/2}(\log\log\Delta)^2
              +\sqrt{\log\Delta}\,\log^*n\right)\)
    bound.
    We may use any supplied degree bound
    \(\widehat\Delta\ge\max\{2,\Delta\}\) in place of \(\Delta\): all
    degree estimates remain valid, and the same proof gives the displayed
    complexity with \(\widehat\Delta\) in place of \(\Delta\).
    In particular, a constant-factor upper bound changes only absolute constants.
    \end{proof}

    \subsection{Wrap up: approximate matching in \texorpdfstring{\(\widetilde O(\log^{1.5}\Delta)\)}{O-tilde(log Delta to the 1.5)} rounds}
    \label{sec:main-wrapup}
    
    We finally show that \Cref{thm:main} follows from \Cref{lem:bipartite},
    with known reductions.
    
    \begin{proof}[Proof of \Cref{thm:main}]
    We first turn \Cref{lem:bipartite} into a constant-approximation oracle
    for arbitrary graphs. For an arbitrary input graph \(G\), form its bipartite
    cover: replace each vertex \(v\) by copies \(v_0,v_1\), and replace every
    edge \(uv\) by \(u_0v_1\) and \(u_1v_0\). The two copy indices supply the
    bipartition, and the maximum degree remains at most \(\Delta\).
    The algorithm on the cover can be run in \(G\) with no round complexity
    overhead. If \(M(G)\) is a matching in \(G\), taking both edges
    \(u_0v_1\) and \(u_1v_0\) for every \(uv\in M(G)\) gives a matching
    in the cover; hence the cover optimum is at least \(2|M(G)|\).
    
    We project a matching in the cover back to \(G\). The resulting multigraph
    has maximum degree at most two, because at most one selected cover edge is
    incident to each of \(v_0\) and \(v_1\). A maximal matching in this
    multigraph contains at least one third of its edges: each selected edge can
    exclude at most itself and one further edge at either endpoint. Such a
    matching is computable in \(O(\log^*n)\) deterministic \(\LOCAL\) rounds on
    a maximum-degree-two graph. Thus \Cref{lem:bipartite}, applied to the
    cover and followed by this projection, is an \(O(1)\)-approximate
    maximum-matching oracle for arbitrary graphs, with the same asymptotic
    round complexity.
    
    We now apply the approximation booster of Fischer, Mitrovi\'c, and
    Uitto~\cite{fischer2022matching}. Their framework turns an \(O(1)\)-approximate
    maximum-matching oracle taking \(T_{\mathrm{match}}\) rounds into a
    \((1+\varepsilon)\)-approximation in
    \(O\!\left((T_{\mathrm{match}}+T_{\mathrm{explore}})
               \operatorname{poly}(1/\varepsilon)\right)\)
    rounds, where \(T_{\mathrm{explore}}\) is the time needed to process disjoint
    connected components of size \(\operatorname{poly}(1/\varepsilon)\).
    In the \(\LOCAL\) model these components can be gathered in
    \(\operatorname{poly}(1/\varepsilon)\) rounds. The oracle graphs created
    by the booster have maximum degree at most
    \(\Delta\operatorname{poly}(1/\varepsilon)\). For fixed \(\varepsilon\),
    using the constant-approximation oracle obtained from \Cref{lem:bipartite} gives the
    claimed bound.
    \end{proof}
\subsection{Corollary: approximate matching in \texorpdfstring{\(\widetilde O(\log^{1.2}n)\)}{O-tilde(log n to the 1.2)} rounds}
\label{sec:vertices}

\verticescorollary*

\begin{proof}[Proof sketch]
The proof follows the clustering-based rounding method of Ghaffari
and Grunau~\cite[Section 5.1]{ghaffarigrunau2023fasterMIS}.
For a parameter \(k\in[1,\log n]\), their method gives a
degree reduction that, in \(\widetilde O(k\log n)\) rounds, constructs
a subgraph \(H\subseteq G\) of maximum degree \(2^{(\log n/k)\operatorname{poly}(\log\log n)}\)
such that \(\OPT(H)=\Omega(\OPT(G))\). Thus any constant-approximate
matching in \(H\) is also a constant-approximate matching in \(G\).

Applying our improved rounding to \(H\) yields such an integral
matching in \(\widetilde O((\log n/k)^{3/2})\) rounds.
Balancing this cost with the construction time gives
\[
 \widetilde O\!\left(k\log n+
       \left(\frac{\log n}{k}\right)^{3/2}\right)
 =\widetilde O\!\left((\log n)^{6/5}\right)
 \qquad\text{for }k=(\log n)^{1/5}.
\]
Finally, the approximation booster of
\cite[Theorem 1.2]{fischer2022matching}, as in the proof of
\Cref{thm:main}, gives a \((1+\varepsilon)\)-approximation with
\(\operatorname{poly}(1/\varepsilon)\) overhead.
\end{proof}

For self-containedness, \Cref{app:vertices} gives a more complete
version of this proof, taking the fast clustering construction
from~\cite[Theorem 2.2]{ghaffarigrunau2023fasterMIS} as given.

\section{Maximal Matching in
  \texorpdfstring{\(\widetilde O(\log^{1.6}n)\)}
  {O-tilde(log n to the 1.6)} Rounds}
\label{sec:maximal}

This section proves \Cref{cor:maximal}, stated in the introduction.
The algorithm assumes unique polynomial-size identifiers and a known
polynomial upper bound on \(n\).

\begin{maximalcorollary}
There is a deterministic distributed algorithm in the \(\LOCAL\) model
that, for any simple \(n\)-vertex graph, computes a maximal matching
with round complexity
\[
 O\!\left((\log n)^{8/5}(\log\log n)^C\right)
\]
for an absolute constant \(C>0\). Logarithmic factors are understood
to be at least one.
\end{maximalcorollary}

\subsection{The framework and the two ingredients}

A maximal matching must leave no edge with two unmatched endpoints.
To express the remaining work, consider the \emph{line graph}
\(H=\mathcal L(G)\): its vertices are the edges of \(G\), and two
vertices are adjacent when their original edges share an endpoint.
An independent set in \(H\) is a matching in \(G\); it is maximal
exactly when that matching is maximal.
We call an edge of \(H\) a \emph{conflict}, since it represents two
original edges that cannot both join a matching.
For an active set \(U\subseteq V(H)\), the residual graph \(H[U]\)
is itself the line graph of \(F=(V(G),U)\).
For \(S\subseteq V(H)\), write \(N_H[S]\) for \(S\) together with
all its neighbors.

We adapt the recursive MIS algorithm of
Ghaffari and Grunau~\cite{GhaffariGrunau2024} through the interface
in \Cref{lem:gg-interface}. The recursion uses a routine that,
given a partition into small-diameter clusters with bounded
\emph{cluster degree}, finds an independent set whose deletion,
together with its neighbors, removes at least half the remaining
edges. Here cluster degree counts the clusters meeting a vertex's
closed neighborhood.

We first implement this halving routine for line graphs, using
weighted support reduction and weighted matching. We then apply
the recursion interface to obtain a maximal matching.
The recursive algorithm and its correctness and round-complexity
proofs appear in \Cref{sec:nd-recursion}, where only the partition
and head-start refinement results of~\cite{GhaffariGrunau2024}
are used as black boxes.

Let \(N\) be a known polynomial upper bound on both \(|V(G)|\)
and \(|V(H)|\); thus \(\log N=\Theta(\log n)\).
The parameter \(k\) controls the stopping point of the recursion.
At a base case, the clusters have diameter \(O(k)\) and cluster degree
\(O(kN^{1/k})\).
The original edge-halving routine costs
\(\widetilde O(k+(\log N/k)^2)\) rounds.
The recursion's total cost is
\(\widetilde O(k\log N+(\log N)^3/k^2)\), minimized at
\(k=(\log N)^{2/3}\), giving the \(5/3\) exponent.
The precise interface we use is stated in \Cref{lem:gg-interface}
below.

For matching, we replace this base-case routine using two ingredients.
First, \Cref{cor:weighted} supplies a constant-factor weighted matching
algorithm in \(\widetilde O((\log\Delta)^{3/2})\) rounds.
Second, we connect its weighted objective to the number of conflicts
eliminated. We initialize a fractional matching in constant time with
weighted value proportional to that number. Independent computations
inside the clusters preserve a constant fraction of this value and
reduce the support degree to \(O(kN^{1/k})\).
The weighted algorithm on this support then eliminates a constant
fraction of the conflicts.
These steps are proved in
\Cref{lem:weighted-support,lem:conflict-halving}.

The resulting edge-halving cost is
\(\widetilde O(k+(\log N/k)^{3/2})\).
The same recursion now costs
\[
 \widetilde O\!\left(
   k\log N+\frac{(\log N)^{5/2}}{k^{3/2}}
 \right),
\]
which is \(\widetilde O((\log N)^{8/5})\) at
\(k=(\log N)^{3/5}\).

\subsection{Preserving weighted value inside clusters}

The next lemma allows clusters to round independently while sharing
physical vertices. Its guarantee holds for any feasible fractional
matching, without requiring that it approximate an optimum.

\begin{lemma}[Weighted support reduction]
\label{lem:weighted-support}
Let \(F\) be a subgraph of the communication graph, let \(w_e\ge0\),
and let \(x\) be a feasible fractional matching on \(F\).
Suppose \(E(F)\) is partitioned into parts \(E_C\), each of which can
be collected at a controller and have its decisions returned in
\(r\) rounds, simultaneously for all parts.
Suppose also that each vertex has incident edges in at most \(D \geq 1\)
parts.
In \(O(r)\) deterministic \(\LOCAL\) rounds one can compute a
feasible fractional matching \(z\) such that
\[
 \sum_e w_ez_e\ge\frac14\sum_e w_ex_e,
 \qquad
 z_e>0\ \Longrightarrow\ z_e\ge\frac1{2D}.
\]
Consequently its support has maximum degree at most \(2D\).
\end{lemma}

\begin{proof}
Within each part $E_C$, give every incident vertex $v$ the integer
capacity
\[
 b_{C,v}
 =\left\lceil D\sum_{\substack{e\in E_C\\e\ni v}}x_e\right\rceil.
\]
The controller processes the edges in nonincreasing weight order,
breaking ties by identifiers. For each edge $e=uv$, it sets $a_e$
to the smaller remaining capacity at $u$ and $v$, and subtracts
$a_e$ from both capacities. Thus $a_e$ is a nonnegative integer,
with no edge-wise upper bound.

We first show that, in each part,
\[
 \sum_{e\in E_C}w_ea_e
 \ge \frac D2\sum_{e\in E_C}w_ex_e.
\]
For a vertex of positive capacity that becomes saturated, let $p_v$
be the weight of the edge that saturated it; otherwise set $p_v=0$.
When an edge $uv$ with two positive-capacity endpoints is processed,
at least one endpoint is already saturated or becomes saturated.
Its saturation edge has weight at least $w_{uv}$, so
$p_u+p_v\ge w_{uv}$.
Every edge assigned positive multiplicity at $v$ is processed no later than the edge that saturates $v$, and therefore has weight at least $p_v$. Hence
\[
 b_{C,v}p_v
 \le \sum_{\substack{e\in E_C\\e\ni v}}w_ea_e.
\]
The assignment $Dx$ respects the capacities $b_{C,v}$, and
$x_e=0$ whenever an endpoint has zero capacity. Consequently,
\[
 D\sum_{e\in E_C}w_ex_e
 \le D\sum_{e=uv\in E_C}(p_u+p_v)x_e
 \le \sum_v b_{C,v}p_v
 \le 2\sum_{e\in E_C}w_ea_e,
\]
as claimed.

Set $z_e=a_e/(2D)$. Summing the preceding bound over all parts gives
\[
 \sum_e w_ez_e\ge\frac14\sum_e w_ex_e.
\]
To verify feasibility, fix a vertex $v$. Parts with zero fractional
load at $v$ have zero capacity there and contribute nothing to $z$.
There are at most $D$ other parts, so
\[
 \sum_{e\ni v}z_e
 \le\frac1{2D}
   \sum_{\substack{C:\,\exists e\in E_C\\e\ni v,\ x_e>0}}
   \left\lceil D\sum_{\substack{e\in E_C\\e\ni v}}x_e\right\rceil
 \le\frac12\sum_{e\ni v}x_e+\frac12
 \le1.
\]
Every positive $z_e$ is an integer multiple of $1/(2D)$.
Feasibility therefore implies that at most $2D$ support edges meet
any vertex.

The controllers perform all greedy computations locally.
Collecting the edge data and returning the decisions takes $r$ rounds,
so the total round complexity is $O(r)$.
\end{proof}

\begin{corollary}[Weighted rounding]
\label{cor:weighted-rounding}
Under the assumptions of \Cref{lem:weighted-support}, a matching
\(M\) satisfying
$
 w(M)\ge\frac1{24}\sum_e w_ex_e
$
can be computed deterministically in
$
 \widetilde O\!\left(r+(\log(2+D))^{3/2}\right)
$
\(\LOCAL\) rounds.
\end{corollary}

\begin{proof}
Apply \Cref{lem:weighted-support} to obtain a feasible fractional
matching \(z\) whose support has maximum degree at most \(2D\) and
whose weighted value is at least \(\frac14\sum_e w_ex_e\).

We first show that this support contains a matching of weight
at least \(\frac12\sum_e w_ez_e\). Process its edges in
nonincreasing weight order, breaking ties by identifiers, and
greedily select an edge whenever both endpoints are free.
Assign each selected edge to itself, and each rejected edge to
one previously selected edge that caused its rejection.
Every edge is thus assigned exactly once, to an edge of at least
its own weight.

Fix a selected edge \(f=uv\). All edges assigned to \(f\) touch
\(u\) or \(v\), so their total fractional mass is at most two.
Consequently,
\[
 \sum_{\substack{e:\,e\text{ assigned to }f}}w_ez_e
 \le w_f\sum_{\substack{e:\,e\text{ assigned to }f}}z_e
 \le w_f\left(\sum_{e\ni u}z_e+\sum_{e\ni v}z_e\right)
 \le2w_f.
\]
Summing over selected edges proves the existence claim.

This greedy algorithm is used only in the analysis.
To compute a matching distributedly, apply \Cref{cor:weighted}
with approximation factor three to the support of \(z\).
The returned matching satisfies
\[
 w(M)\ge\frac16\sum_e w_ez_e
       \ge\frac1{24}\sum_e w_ex_e.
\]
Since the support has maximum degree at most \(2D\), this takes
\(\widetilde O((\log(2+D))^{3/2})\) rounds, in addition to the
\(O(r)\) rounds for support reduction.
\end{proof}

\subsection{An independent set that eliminates many conflicts}

\begin{lemma}[Halving the conflicts]
\label{lem:conflict-halving}
Let \(H=\mathcal L(G)\), let \(U\subseteq V(H)\),
and let \(\mathcal C\) be a partition of \(H\) with
strong diameter at most \(r\ge1\).
Suppose every vertex in \(U\) has cluster degree at most \(D\ge1\).
A deterministic routine computes an independent set \(P\subseteq U\)
such that deleting \(P\) and its neighbors from \(U\) removes at least
half the edges of \(H[U]\), that is,
\[
 |E(H[U\setminus N_H[P]])|
 \le\tfrac12|E(H[U])|,
\]
in \(\widetilde O\!\left(r+(\log(2+D))^{3/2}\right)\) rounds.
\end{lemma}

\begin{proof}
We first find an independent set whose deletion, together with its
neighbors, removes a constant fraction of the conflicts. Repeating
this construction a constant number of times gives the lemma.

View \(U\) as an edge set of \(G\), and let \(F=(V(G),U)\).
For each active edge \(e\), define
\[
 d_e=\deg_{H[U]}(e),\qquad
 w_e=\sum_{f\in N_H[e]\cap U}d_f,\qquad
 x_e=
 \begin{cases}
  1/(4d_e),&d_e>0,\\
  0,&d_e=0.
 \end{cases}
\]
These quantities can be computed in \(O(1)\) physical rounds:
for \(e=uv\), we have \(d_e=\deg_F(u)+\deg_F(v)-2\).

The assignment \(x\) is a feasible fractional matching on \(F\).
Indeed, at a vertex of degree \(d\ge2\), every incident edge
satisfies \(d_e\ge d-1\), so the total load is at most
\(d/(4(d-1))\le1/2\).
At a vertex of degree at most one, the load is at most \(1/4\).
Moreover,
\[
 \sum_e w_ex_e
 \ge\frac14\sum_{\{e,f\}\in E(H[U])}
       \left(\frac{d_f}{d_e}+\frac{d_e}{d_f}\right)
 \ge\frac12|E(H[U])|.
\]
Here the first inequality discards the nonnegative contributions
from each edge to its own weight, and the second uses
\(d_f/d_e+d_e/d_f\ge2\).
Both degrees are positive whenever \(\{e,f\}\in E(H[U])\).

Assign each active edge to its cluster in \(\mathcal C\).
The controller of each cluster can collect its assigned edges'
data and return decisions in \(O(r)\) physical rounds.
Furthermore, each physical vertex has incident active edges in
at most \(D\) clusters: fixing any such edge \(e\), all the others
belong to \(N_H[e]\), which meets at most \(D\) clusters.
Thus \Cref{cor:weighted-rounding} returns a matching \(M\) of \(F\)
satisfying
\[
 w(M)\ge\frac1{24}\sum_e w_ex_e
       \ge\frac1{48}|E(H[U])|
\]
in \(\widetilde O(r+(\log(2+D))^{3/2})\) rounds.

We next relate this weight to the number of conflicts removed.
Let \(R\) count the edges of \(H[U]\) removed by deleting
\(N_H[M]\cap U\).
Since \(M\) is a matching in \(G\), each active edge belongs to
the closed neighborhoods of at most two edges of \(M\).
Consequently,
\[
 w(M)
 =\sum_{e\in M}\sum_{f\in N_H[e]\cap U}d_f
 \le2\sum_{f\in N_H[M]\cap U}d_f
 \le4R.
\]
For the last inequality, every conflict counted in the degree sum
is removed, and each is counted at most twice. Hence
\[
 R\ge\frac1{192}|E(H[U])|.
\]

Repeat this construction for \(\lceil192\ln2\rceil\) iterations,
each time deleting the selected edges and their neighbors from
the active set and recomputing the weights and fractional values.
The partition remains fixed and satisfies the same bounds on
every residual active set.
Each iteration leaves at most a \(191/192\) fraction of the
current conflicts, so the final number is at most
\[
 \left(\frac{191}{192}\right)^{\lceil192\ln2\rceil}
 |E(H[U])|
 \le\frac12|E(H[U])|.
\]
The selected edges form a matching in \(G\), since every iteration
deletes all edges sharing an endpoint with its selection.
Their union, viewed as vertices of \(H\), is therefore the required
independent set \(P\).
\end{proof}

\subsection{The independent set recursion, and its round complexity}

The following interface isolates the recursion from the routine used
to halve the remaining edges. It follows the structure
of ~\cite[Algorithm~2]{GhaffariGrunau2024}; we prove the stated
guarantee in \Cref{sec:nd-recursion} using only two lemmas from that paper,
quoted there.

\begin{restatable}[Recursion interface]{lemma}{recursioninterface}
\label{lem:gg-interface}
Fix a graph $\bar{G}$ with at most $N$ vertices and an integer
$k\in[(\log N)^{0.01},(\log N)^{0.99}]$.
Suppose that for every $U\subseteq V(\bar{G})$ and partition $\mathcal C$ of $\bar{G}$ with strong
diameter at most $100k$ and such that each node in $U$ has cluster degree at most
$\lceil100kN^{1/k}\rceil$,
a deterministic routine $\textsc{Half}(U,\mathcal C,k)$ returns a
locally marked independent set $P\subseteq U$ such that deleting $P$
and its neighbors from $U$ removes at least half the edges of
$\bar{G}[U]$, that is,
\[
 |E(\bar{G}[U\setminus N_{\bar{G}}[P]])|
 \le\tfrac12|E(\bar{G}[U])|,
\]
in at most $A(k,N)\ge1$ rounds, where $N$ is an implicit input. Here cluster degree counts the
clusters meeting a vertex's closed neighborhood.
Then an MIS of $\bar{G}$ is computable in
\[
 \widetilde O\!\left(k\log N+\log (N)\cdot A(k,N)\right)
\]
rounds. 
\end{restatable}

\begin{proof}[Proof of \Cref{cor:maximal}]
Apply \Cref{lem:gg-interface} with
$\bar{G}=H=\mathcal L(G)$ and $k=\lceil(\log N)^{3/5}\rceil$.
For an active set $U$, implement $\textsc{Half}$ using
\Cref{lem:conflict-halving}. Its matching of $G$ is returned as an
independent vertex set of $H$. Deleting its closed neighborhood in
$H$ removes exactly the original edges incident to that matching,
so the halving guarantee is precisely the one required by the interface.

With $r=100k$ and $D=\lceil100kN^{1/k}\rceil$,
\Cref{lem:conflict-halving} takes
\[
 A(k,N)
 =\widetilde O\!\left(
   k+(\log(2+\lceil100kN^{1/k}\rceil))^{3/2}
 \right)
 =\widetilde O\!\left(k+(\log N/k)^{3/2}\right)
\]
rounds.
Consequently, the total complexity is
\[
 \widetilde O\!\left(
   k\log N+(\log N)(\log N/k)^{3/2}
 \right)
 =\widetilde O((\log N)^{8/5})
 =\widetilde O((\log n)^{8/5}).
\]
The resulting MIS of $H$ is a maximal matching of $G$.
\end{proof}

    \bibliographystyle{alpha}
    \bibliography{ref}
    
    \appendix
    \section{Missing details}\label{app:missing-details}\label{app:fractional-matching}
    
    \begin{proof}[Proof of \Cref{lem:init}]
    Let us denote a maximum matching of \(G\) by \(M^*\).
    We set \(a=\lceil\log_2\Delta\rceil\) and start with \(f_e=2^{-a}\).
    For \(a\) rounds, we double every edge whose two endpoints currently have
    \(f\)-load at most \(1/2\).
    Loads stay at most one: a vertex with any doubled incident edge had load
    at most \(1/2\), and its load increases by at most a factor of two.
    Every edge has an endpoint of final load greater than \(1/2\).
    Indeed, otherwise both endpoint loads were always at most \(1/2\), so
    that edge doubled in every round and reached value one, a contradiction.
    The endpoints of a maximum matching are distinct, hence
    \[
     2\sum_e f_e=\sum_v\sum_{e\ni v}f_e\ge|M^*|/2.
     \]
    Thus \(\sum_e f_e\ge|M^*|/4\). The edge values lie
    between \(2^{-a}\ge1/(2\Delta)\) and one.
    This is the standard water-filling initialization, as in
    \cite[Lemma 4.5]{fischer2020improved}.
    \end{proof}

    \begin{proof}[Proof of \Cref{lem:colors}]
    We use deterministic color reduction \cite{linial92} on
    \(L(G)^{R+1}\), whose maximum degree is \(\Delta^{O(R)}\).
    It gives a proper coloring \(\chi\) with \(\Delta^{O(R)}\) colors in
    \(O(\log^*n)\) power-graph rounds. A power-graph round costs \(O(R)\)
    physical rounds. At each nonisolated vertex \(v\), we assign its copies
    distinct incident edges, and color a copy assigned edge \(e\) by
    \((\chi(e),b)\), where \(b\in\{0,1\}\) indicates which endpoint of
    \(e\) is \(v\), ordered by identifiers. Copies at the same vertex
    receive distinct colors. For creators at distance at most \(R\),
    distinct assigned edges have line-graph distance at most \(R+1\),
    and hence distinct colors; if the assigned edge is the same, the
    endpoint bits distinguish the copies. At isolated vertices, we color
    the copies by local indices with a separate tag.
    For simulation, we collect and forward all virtual messages along their
    specified routes in parallel. The \(\LOCAL\) model has no congestion
    restriction. We retain original identifiers and copy indices for
    routing: the new colors need not be globally unique.
    \end{proof}
    
    \begin{proof}[Proof of \Cref{lem:blocks}]
    We describe the construction using the supplied coloring. Without such
    a coloring, we use distinct copy identifiers, obtained from the original
    identifiers and local copy indices, in its place. These have polynomial
    range in \(n\), giving the stated \(O(\ell\log^*n)\) bound.
    We explore to distance \(\ell\) to recognize and gather all excluded
    components. On the other components, we set \(S_0=V(H)\) and
    \(t=\lceil\log_2(8\ell)\rceil\).
    For \(j=1,\ldots,t\), we form \(K_j\) on \(S_{j-1}\), joining distinct
    vertices at \(H\)-distance at most \(2^j\), and choose an MIS \(S_j\)
    of \(K_j\).
    
    For \(j=1\), \(K_j\) has degree at most four. For \(j\ge2\),
    members of \(S_{j-1}\) are more than \(2^{j-1}\) apart, so at most two
    neighbors lie in either direction within distance \(2^j\).
    Thus again the degree is at most four.
    The copy colors properly color \(K_j\), since \(2^j<16\ell\).
    We compute its MIS by color reduction to a constant palette followed
    by greedy selection, in \(O(1+\log^*\zeta)\) virtual rounds
    \cite{linial92}. Each such round costs \(O(2^j)\) physical rounds.
    
    We designate the vertices of \(S_t\) as block leaders; they are more than
    \(2^t\ge8\ell\) apart.
    Maximality at each stage implies that every vertex is within distance
    \(\sum_{j=1}^t2^j<32\ell\) of a block leader.
    We assign each vertex to a closest block leader, breaking ties by its color.
    Tied block leaders are within distance \(64\ell\), so their colors differ.
    On a path or cycle these cells are intervals, or the whole component if
    there is only one block leader. Each cell lies in a radius-\(32\ell\) ball,
    so its size is at most \(64\ell+1\).
    If there are several block leaders, every vertex within distance \(4\ell\)
    of a block leader is strictly closer to it than to any other block leader.
    Such a cell has at least \(\ell\) vertices, including for a block leader
    near a path endpoint. If the component has only one block leader, its cell
    has at least \(\ell\) vertices by the exclusion of short components.
    We gather each block's information at its block leader in another
    \(O(\ell)\) rounds.
    
    The radii \(2^j\) sum to \(O(\ell)\), proving the stated time bound.
    Finally, consecutive selected cuts are separated by at most two
    consecutive blocks. A true path endpoint is at most one end block away
    from its nearest cut. For a one-block cycle, its sole cut opens the
    entire cycle, whose length is \(O(\ell)\).
    These observations prove the assertion about remaining paths.
    \end{proof}
    
    \section{Extension to weighted matching}
    \label{app:weighted}

    We assume \(0<\varepsilon\le1/2\). This suffices for
    \Cref{cor:weighted}, since a smaller \(\varepsilon\) gives a stronger
    approximation guarantee.
    
    \begin{weightedcorollary}
    There is a deterministic distributed algorithm in the \(\LOCAL\) model
    that, for any \(0<\varepsilon\le1/2\) and any \(n\)-vertex graph of maximum
    degree \(\Delta\) with nonnegative edge weights, computes a
    \((2+\varepsilon)\)-approximation to maximum-weight matching with
    round complexity
    \[
     O\!\left(\log(1/\varepsilon)\,
     \min\left\{
     (\log n)^{6/5}(\log\log n)^C,\,
     (\log\Delta)^{3/2}(\log\log\Delta)^2
           +\sqrt{\log\Delta}\,\log^*n
     \right\}\right)
    \]
    for an absolute constant \(C\). The round bound is independent of the weight range;
    its dependence on \(\varepsilon\) is explicitly displayed.
    \end{weightedcorollary}
    
    \begin{proof}[Proof of \Cref{cor:weighted}]
    The algorithm assumes unique polynomial-size identifiers, a known
    polynomial upper bound on \(n\), and a known constant-factor upper
    bound on \(\Delta\). The \(n\)-based bound alone does not require
    the degree bound, and the degree-based bound alone has the input
    assumptions specified in \Cref{sec:degree}.
    We use the weight-class and gain-improvement
    reductions from~\cite{fischer2020improved,lotkerMatchingImproved}; the
    following argument makes their dependence on the unweighted oracle explicit.
    
    \smallskip\noindent
    \textit{A constant approximation from parallel weight classes.}
    We discard zero-weight edges and round each remaining weight down to a
    power of five, which we denote by \(\widehat w_e\).
    For every integer \(i\), we apply either \Cref{thm:main} or
    \Cref{cor:ptas-vertices}, with approximation factor two, to the
    subgraph of edges with \(\widehat w_e=5^i\), obtaining
    a matching \(M_i\). We run all nonempty classes concurrently and set
    \(J=\bigcup_i M_i\).
    We retain an edge of \(J\) if neither endpoint has an edge of \(J\) in a
    higher class. The retained set \(M\) is a matching: edges in one class
    are already disjoint, and two incident edges in different classes
    cannot both survive.
    
    An edge of rounded weight \(5^i\) has at most one incident edge per
    lower class at each endpoint. Their total rounded weight is at most
    \(2\sum_{j<i}5^j=5^i/2\).
    We charge each discarded edge to any incident edge in a higher class,
    whether or not that edge survives. Summing the preceding bound over
    all edges of \(J\) gives
    \(\widehat w(J\setminus M)\le\widehat w(J)/2\).
    For a maximum-weight matching \(M^*\), the factor-two guarantee
    in each class also gives
    \[
     \widehat w(J)\ge\tfrac12\widehat w(M^*)
     \ge\tfrac1{10}w(M^*).
    \]
    Hence \(w(M)\ge\widehat w(M)\ge\OPT_w(G)/20\).
    The selection and weight comparisons take \(O(1)\) additional rounds.
    All class algorithms have maximum degree at most \(\Delta\), and
    their messages can be bundled in \(\LOCAL\), so the round bound is
    that of the chosen unweighted oracle for a fixed approximation
    factor, regardless of how many weight classes occur. The two choices
    give the degree-based and the \(n\)-based bounds, respectively.
    When both bounds are available, we use the common input bounds to
    choose the oracle with the smaller guaranteed round budget, with
    the same choice at every vertex and in every class. This realizes
    the minimum of the two bounds without comparing matching weights.
    
    \smallskip\noindent
    \textit{Improving the factor to \(2+\varepsilon\).}
    We start with \(M_0=\emptyset\). Given \(M_t\), we assign each edge the gain
    \[
     g_t(e)=\max\!\Bigl\{0,
     w_e-\sum_{\substack{f\in M_t\\f\cap e\ne\emptyset}}w_f\Bigr\}.
    \]
    We apply the preceding 20-approximation to these gains, omitting edges
    of zero gain, and denote its output by \(A_t\). We insert \(A_t\) into
    \(M_t\) and delete the old edges incident to \(A_t\), obtaining
    \(M_{t+1}\). Each deleted old edge is charged at least once in the
    gain sum, so
    \(w(M_{t+1})-w(M_t)\ge g_t(A_t)\).
    On the other hand, each edge of \(M_t\) meets at most two edges of
    \(M^*\), and therefore
    \[
     g_t(M^*)\ge\OPT_w(G)-2w(M_t),\qquad
     w(M_{t+1})\ge w(M_t)+\frac{\OPT_w(G)-2w(M_t)}{20}.
    \]
    Induction yields
    \(w(M_t)\ge\tfrac12(1-(9/10)^t)\OPT_w(G)\).
    We take \(t=c\log(1/\varepsilon)\) for a sufficiently large absolute
    constant \(c\), obtaining \(w(M_t)\ge\OPT_w(G)/(2+\varepsilon)\).
    Every gain computation and update takes \(O(1)\) rounds, and every
    oracle call uses a subgraph of the original graph. This proves the
    claimed \(O(\log(1/\varepsilon))\) overhead.
    \end{proof}

\section{Proof of the \texorpdfstring{\(n\)}{n}-dependent approximate matching bound}
\label{app:vertices}

Here we give a more complete proof of \Cref{cor:ptas-vertices}, assuming
the fast clustering construction of Ghaffari and
Grunau~\cite{ghaffarigrunau2023fasterMIS}. We focus on a constant
approximation, which we can sharpen to a \((1+\varepsilon)\)-approximation
with \(\operatorname{poly}(1/\varepsilon)\) overhead in the same manner
as in \Cref{sec:main-wrapup}.

We use the following consequence of
\cite[Theorem 2.2]{ghaffarigrunau2023fasterMIS}, with size bound \(2n\).

\begin{lemma}[Ghaffari--Grunau clustering]\label{lem:weighted-clusters}
For an \(n\)-vertex graph \(G\) with node importance weights
\(w_v\in[1/(2n),1]\) and a parameter \(k\in[1,\log n]\), there is a
deterministic \(\LOCAL\) algorithm that, in \(\widetilde O(k\log n)\)
rounds, computes a set \(U\subseteq V(G)\) and a partition \(\mathcal C\) of
\(U\) into clusters of diameter \(O(k)\), measured in \(G\), such that
\[
 \sum_{v\notin U}w_v\le\frac1{10}\sum_v w_v,
 \qquad
 \deg_{\mathcal C}(v)\le2^{(\log n/k)\operatorname{poly}(\log\log n)}
 \quad\text{for every }v\in U.
\]
\end{lemma}

\paragraph{Fractional Matching, and Matching-Preserving Clustering.}
By \Cref{lem:init}, in \(O(\log n)\) rounds we obtain a feasible
fractional matching \(f\) with \(\sum_e f_e\ge\OPT(G)/4\) and
\(f_e\ge1/(2n)\) on every edge. We omit isolated vertices and set the
importance weight of each node \(v\) to be \(w_v=\sum_{e\ni v}f_e\).
This is the fractional matching weight lost by discarding the edges
incident to \(v\) if \(v\) is not clustered. These importance weights
satisfy the hypotheses of \Cref{lem:weighted-clusters}. We apply this lemma
and retain only the edges of \(G[U]\). Their fractional matching weight satisfies
\[
 \sum_{e\in E(G[U])}f_e
 \ge\sum_e f_e-\sum_{v\notin U}w_v
 \ge\frac45\sum_e f_e
 =\Omega(\OPT(G)),
\]
since \(\sum_v w_v=2\sum_e f_e\).

\paragraph{Rounding inside clusters.}
Next, we argue that by rounding inside each cluster, in \(O(k)\) rounds
we can compute a
feasible \(2^{-(\log n/k)\operatorname{poly}(\log\log n)}\)-fractional matching \(z\) on
\(G[U]\) that preserves the fractional matching size up to a constant:
\[
 \sum_e z_e\ge\frac14\sum_{e\in E(G[U])}f_e=\Omega(\OPT(G)).
\]
This gives a support graph \(H\subseteq G\) with
\(\Delta(H)\le2^{(\log n/k)\operatorname{poly}(\log\log n)}\) and
\(\OPT(H)=\Omega(\OPT(G))\).
To obtain \(z\), we apply \Cref{lem:weighted-support} with unit edge
weights. We assign each retained edge to the cluster of its endpoint
with the larger identifier. Each vertex then participates in at most
\(2^{(\log n/k)\operatorname{poly}(\log\log n)}\) cluster computations. We gather the edges
assigned to each cluster, including its boundary edges, at its cluster
leader and return the resulting decisions in \(O(k)\) rounds,
concurrently for all clusters. These are precisely the
hypotheses of \Cref{lem:weighted-support}, which supplies the claimed
rounding guarantee.

The degree bound on \(H\) follows from the fractionality and
feasibility of \(z\). For the matching guarantee, the endpoints of a
maximum matching in \(H\) cover every edge of \(H\), so feasibility
gives \(\OPT(H)\ge\tfrac12\sum_e z_e=\Omega(\OPT(G))\).

\paragraph{Wrapping up.}
We apply \Cref{thm:main} to \(H\) with a constant approximation factor.
This takes
\(\widetilde O((\log n/k)^{3/2})\) rounds and returns a
constant-approximate matching of \(G\). Since \(H\) is a subgraph
of \(G\), each of its rounds is one communication round on \(G\).
Including clustering and the preceding steps, the total is
\[
 \widetilde O\!\left(k\log n+
       \left(\frac{\log n}{k}\right)^{3/2}\right)
 =\widetilde O\!\left((\log n)^{6/5}\right)
 \qquad\text{for }k=(\log n)^{1/5}.
\]
Together with the approximation boosting noted above, this proves
\Cref{cor:ptas-vertices}.

  % Replace the entire recursion-interface appendix section with this block.
  % Requires the existing algorithm and algpseudocode packages.

 \section{Proof of the independent set recursion}
\label{sec:nd-recursion}

We prove \Cref{lem:gg-interface}, which we restate here for convenience.

\recursioninterface*

Throughout this section, we assume that $\textsc{Half}$
satisfies the stated guarantees. We first establish correctness and
then bound the round complexity.

Informally, the recursion prepares the active vertices for the
halving routine by improving their head-start labels.
Each refinement identifies a subset with better labels while
bounding the number of active edges outside its induced graph.
We make two successive recursive calls on this subset, with the
second call handling what remains after deleting the first call's
output and its neighbors. Together, these calls reduce the remaining
edge count enough to accommodate the refinement loss.
Once the labels are sufficiently good, we construct a partition
meeting the halving routine's assumptions and repeatedly apply that
routine. At the root, the resulting independent set leaves an
edgeless residual graph, whose vertices can all be added to obtain
an MIS.

For a partition $\mathcal C$, write
\[
 \deg_{\mathcal C}(v)
 =\bigl|\{C\in\mathcal C:C\cap N_{\bar{G}}[v]\ne\varnothing\}\bigr|.
\]
For a head-start function $h:V(\bar{G})\to\mathbb N_0$, let
$S_i(v)=\{u:\operatorname{dist}_{\bar{G}}(u,v)=i\}$ and define
\[
 \operatorname{bad}_{h,t}(v)
 =\max_{0\le i\le t}
 \bigl|\{u\in S_i(v):h(u)=\max_{z\in S_i(v)}h(z)\}\bigr|,
\]
with empty spheres contributing zero. Thus badness counts the
largest number of vertices tied for the maximum head start on
any distance sphere of radius at most $t$.

All calls have $N$ as an implicit input value.

  \paragraph{The two lemmas from Ghaffari-Grunau~\cite{GhaffariGrunau2024}.}
  We use the following forms of the partition and refinement results.

  \begin{lemma}[Partition from head starts,
  {\cite[Lemma~2.1]{GhaffariGrunau2024}}]
  \label{lem:nd-partition}
  Let $s\ge1$ be an integer and let
  $h:V(\bar{G})\to\mathbb N_0$ satisfy $\max h\le s$.
  A deterministic algorithm
  $\mathcal A_{\mathrm{L}\ref{lem:nd-partition}}(h,s)$ computes in
  $O(s)$ rounds a partition $\mathcal C$ of strong diameter at most
  $10s$ with
  \[
  \deg_{\mathcal C}(v)
  \le10s\operatorname{bad}_{h,10s}(v)
  \qquad(v\in V(\bar{G})).
  \]
  \end{lemma}

  \begin{lemma}[Head-start refinement,
  {\cite[Corollary~6.2]{GhaffariGrunau2024}}]
  \label{lem:nd-refinement}
  There is an absolute constant $c$ such that the following holds.
  Let $U\subseteq V(\bar{G})$ and $M_U\ge|E(\bar{G}[U])|$,
  let $k\ge1$ be an integer, and let
  $\max\{c,k\}\le B\le N$. Suppose
  $h:V(\bar{G})\to\mathbb N$ satisfies
  \[
  \max_{u\in U}h(u)\le10k,\qquad
  \operatorname{bad}_{h,100k}(u)\le B\quad(u\in U).
  \]
  A deterministic algorithm
  $\mathcal A_{\mathrm{L}\ref{lem:nd-refinement}}(U,M_U,B,k,h)$
  computes in $\widetilde O(k\log B\,\log^*N)$ rounds a function
  $h':V(\bar{G})\to\mathbb N$ satisfying $\max h'\le2\max h+1$ and
  \[
  |E(\bar{G}[U])\setminus E(\bar{G}[U'])|\le M_U/B^3,
  \]
  where
  \[
  \varepsilon_B=(\log_2\log_2B)^{-2},
  \qquad U'=\{u\in U:\operatorname{bad}_{h',100k}(u)\le B^{1/2+\varepsilon_B}\}.
  \]
  \end{lemma}

  The recursion follows
  \cite[Algorithm~2]{GhaffariGrunau2024}, using repeated halving in
  the base case.

  \begin{algorithm}[tbp]
  \caption{Recursive independent-set computation}
  \label{alg:nd-recursion}
  \small
  \begin{algorithmic}[1]
  \Require Fixed graph $\bar{G}$ and parameters $N,k$.
  \Procedure{AlmostMIS}{$U,M_U,B,h$}
    \If{$B\le N^{1/k}$}
      \State $I\gets\Call{BaseIS}{U,k,h}$
      \State \Return $I$
    \Else
      \State $h_{\rm rec}\gets
        \mathcal A_{\mathrm{L}\ref{lem:nd-refinement}}(U,M_U,B,k,h)$
      \State $\varepsilon_B\gets1/(\log_2\log_2B)^2$
      \State $B_{\rm rec}\gets B^{1/2+\varepsilon_B}$
      \State $U_1\gets\{u\in U:\operatorname{bad}_{h_{\rm rec},100k}(u)
                                        \le B_{\rm rec}\}$
      \State $I_1\gets\Call{AlmostMIS}{U_1,M_U,B_{\rm rec},h_{\rm rec}}$
      \State $U_2\gets U_1\setminus N_{\bar{G}}[I_1]$
      \State $M_{U_2}\gets M_U/B_{\rm rec}^2$
      \State $I_2\gets\Call{AlmostMIS}{U_2,M_{U_2},B_{\rm rec},h_{\rm rec}}$
      \State \Return $I_1\cup I_2$
    \EndIf
  \EndProcedure
  \Statex
  \Procedure{BaseIS}{$U,k,h$}
    \State $\mathcal C\gets
      \mathcal A_{\mathrm{L}\ref{lem:nd-partition}}(h,10k)$
    \State $I\gets\varnothing$; $W\gets U$
    \For{$t=1,\ldots,\lceil200(\log N)/k\rceil$}
      \State $P\gets\Call{Half}{W,\mathcal C,k}$
      \State $I\gets I\cup P$
      \State $W\gets W\setminus N_{\bar{G}}[P]$
    \EndFor
    \State \Return $I$
  \EndProcedure
  \Statex
  \Procedure{ComputeMIS}{}
    \State $h(v)\gets1$ for every $v\in V(\bar{G})$
    \State $I\gets\Call{AlmostMIS}{V(\bar{G}),N^2,N,h}$
    \State \Return $I\cup\bigl(V(\bar{G})\setminus N_{\bar{G}}[I]\bigr)$
  \EndProcedure
  \end{algorithmic}
  \end{algorithm}

  Both children receive the same stored function $h_{\rm rec}$;
  labels computed inside the first child do not modify it.

  \begin{theorem}[Correctness of the recursion]
  \label{thm:nd-recursion}
  Under the stated halving assumption, for sufficiently large $N$,
  Algorithm~\ref{alg:nd-recursion} terminates, all subroutine calls are
  valid, and every reached call $\textsc{AlmostMIS}(U,M_U,B,h)$ returns
  an independent set $I\subseteq U$ with
  \begin{equation}
  \label{eq:nd-recursive-guarantee}
  |E(\bar{G}[U\setminus N_{\bar{G}}[I]])|<M_U/B^2.
  \end{equation}
  Consequently, $\textsc{ComputeMIS}$ returns an MIS of $\bar{G}$.
  \end{theorem}

  \begin{proof}
  The edge-count induction follows the correctness proof of~\cite[Lemma~6.4]{GhaffariGrunau2024}. We include the argument here and verify the head-start hypotheses for the stated range of $k$.

  \bigskip\noindent
  \textbf{Claim 1: The recursion has depth at most
  $\lceil\log_2k\rceil+1$, and the head-start bounds fit within $10k$.}

  The parameter $B$ starts at $N$ and is replaced by
  $B^{1/2+\varepsilon_B}$ in both children. At an internal call,
  $\log_2B>\log N/k$, so
  \[
  \varepsilon_B\le\varepsilon_*:=
  \frac1{(\log_2(\log N/k))^2}.
  \]
  The assumed range of $k$ gives
  \[
  \frac{\log N}{k}\ge(\log N)^{0.01}\longrightarrow\infty,
  \qquad
  \varepsilon_*\log_2k
  \le\frac{0.99\log_2\log N}{(0.01\log_2\log N)^2}\longrightarrow0.
  \]
  Consequently, for sufficiently large \(N\), the following argument applies to every \(k\) in the stated range. Along any path of $j$ refinements,
  \[
  \log_2B
  \le (\log N)(\tfrac12+\varepsilon_*)^j
  =\frac{\log N}{2^j}(1+2\varepsilon_*)^j.
  \]
  The last factor accounts for the accumulated deviation from exact
  halving. For every $j\le\lceil\log_2k\rceil+1$,
  \[
  (1+2\varepsilon_*)^j
  \le\exp(2\varepsilon_*j)
  \le\exp\!\bigl(2\varepsilon_*(\log_2k+2)\bigr)
  <2
  \]
  for sufficiently large $N$. At depth
  $j=\lceil\log_2k\rceil+1$, we also have $2^j\ge2k$. Consequently,
  \[
  \log_2B
  \le\frac{\log N}{2^j}(1+2\varepsilon_*)^j
  <\frac{\log N}{2k}\cdot2
  =\frac{\log N}{k}.
  \]
  Thus every call reaching this depth is a base case. The extra level
  supplies a factor-of-two reduction beyond the target $\log N/k$, which
  absorbs the accumulated correction factor.

  It remains to bound the head starts. The root has $h\equiv1$, and
  each valid refinement satisfies $\max h'\le2\max h+1$.
  Induction on the depth therefore gives $\max h\le2^{j+1}-1$.
  Using the depth bound just proved,
  \[
  \max h
  \le2^{j+1}-1
  \le2^{\lceil\log_2k\rceil+2}-1
  \le8k-1<10k.
  \]
  Moreover, $\log N/k\ge(\log N)^{0.01}$ eventually exceeds
  $\log_2 k\le0.99\log_2\log N$. Thus every internal call has
  $B>N^{1/k}>\max\{c,k\}$ for sufficiently large $N$. Since
  $1/2+\varepsilon_B\le1/2+\varepsilon_*<1$, the updates also preserve
  $B\le N$. Claim~2 verifies the remaining hypotheses needed to apply
  the refinement lemma.

  \bigskip\noindent
  \textbf{Claim 2: Every call with valid input invariants is
  well-defined and satisfies~\eqref{eq:nd-recursive-guarantee}.}

  More precisely, consider a call at depth $j$ with the prescribed
  parameter $B$, and suppose
  \[
  M_U>0,\qquad |E(\bar{G}[U])|\le M_U,\qquad
  \max h\le2^{j+1}-1,\qquad
  \operatorname{bad}_{h,100k}(u)\le B\quad(u\in U).
  \]
  We induct on the remaining depth from Claim~1. In addition
  to the output guarantee, the induction checks the inputs of every
  subroutine and recursive call.

  \emph{Base case.}
  If $B\le N^{1/k}$, Claim~1 gives $\max h<10k$, so
  Lemma~\ref{lem:nd-partition} applies with $s=10k$. The resulting
  partition has strong diameter at most $100k$ and cluster degree at
  most $100kB\le\lceil100kN^{1/k}\rceil$ at every vertex of $U$. Thus it meets the
  halving interface. The same partition meets that interface on every
  subsequent subset $W\subseteq U$, since both the graph and the
  partition stay fixed.

  Each iteration selects an independent set from $W$ and removes its
  closed neighborhood. Later selections are therefore disjoint from,
  and nonadjacent to, all earlier selections. Their union $I$ is
  independent, and the final active set is exactly
  $U\setminus N_{\bar{G}}[I]$. Repeated halving gives
  \[
  |E(\bar{G}[U\setminus N_{\bar{G}}[I]])|
  \le2^{-\lceil200(\log N)/k\rceil}|E(\bar{G}[U])|
  \le M_UN^{-200/k}<M_U/B^2.
  \]
  The final inequality follows from $B\le N^{1/k}$ and $M_U>0$.

  \emph{Recursive case.}
  Suppose $B>N^{1/k}$. The input invariants and Claim~1 verify all
  hypotheses of Lemma~\ref{lem:nd-refinement}. Its output satisfies
  $\max h_{\rm rec}\le2^{j+2}-1$, and every vertex of $U_1$ has
  badness at most $B_{\rm rec}$ under this function. Moreover,
  \begin{equation}
  \label{eq:nd-refinement-loss}
  |E(\bar{G}[U])\setminus E(\bar{G}[U_1])|\le M_U/B^3.
  \end{equation}
  Thus refinement prepares $U_1$ for recursion while bounding all
  edges incident to the temporarily excluded vertices $U\setminus U_1$.

  Since $U_1\subseteq U$, the original bound $M_U$ is valid for the
  first child. Applying the inductive hypothesis to that child gives
  an independent set $I_1\subseteq U_1$ and
  \[
  |E(\bar{G}[U_2])|<M_U/B_{\rm rec}^2,
  \qquad U_2=U_1\setminus N_{\bar{G}}[I_1].
  \]
  This validates the second child's input
  $M_{U_2}=M_U/B_{\rm rec}^2>0$. Its other invariants hold because
  $U_2\subseteq U_1$ and both children receive the same stored
  $h_{\rm rec}$. In particular, badness is measured in the fixed
  graph and does not change when the active set is restricted.
  The second child therefore leaves fewer than
  $M_{U_2}/B_{\rm rec}^2=M_U/B_{\rm rec}^4$ edges.
  Its output $I_2$ is contained in $U_2$, so $I_1\cup I_2$ is
  independent.

  To bound the edges left in the parent's active set, first count those
  with both endpoints in $U_1$. The remaining edges of this type are
  exactly those left after both children, and hence are covered by the
  second child's guarantee. All other remaining edges
  are covered by~\eqref{eq:nd-refinement-loss}. Hence the total is
  less than
  \[
  \frac{M_U}{B^3}+\frac{M_U}{B_{\rm rec}^4}
  =\frac{M_U}{B^2}\left(B^{-1}+B^{-4\varepsilon_B}\right)
  <\frac{M_U}{B^2}.
  \]
  For the last inequality, both terms in parentheses tend to zero as
  $B\to\infty$: indeed,
  \[
  B^{-4\varepsilon_B}
  =2^{-4\log_2B/(\log_2\log_2B)^2}\longrightarrow0.
  \]
  Every internal call has $\log_2B>\log N/k\to\infty$, so the inequality
  holds uniformly throughout the recursion for sufficiently large $N$.
  The two children thus reduce the prepared part enough to accommodate
  the refinement loss, completing the induction.

  \bigskip\noindent
  \textbf{Claim 3: The final completion produces a maximal independent set.}

  At the root, $M_U=N^2>0$ bounds the number of edges,
  $h\equiv1$ satisfies the depth-zero label bound, and every badness
  value is at most $|V(\bar{G})|\le N=B$. Claim~2 therefore applies.
  All calls are valid, and the finite recursion from Claim~1 terminates
  because each subroutine and each base-case loop terminates.

  The root output $I$ leaves fewer than $N^2/N^2=1$ edges. Thus the
  vertices in $V(\bar{G})\setminus N_{\bar{G}}[I]$ form an independent
  set and have no neighbor in $I$, so adding all of them preserves
  independence. Every vertex omitted from the final output has a
  neighbor in $I$. This proves maximality. Bounded $N$ is handled
  directly.
  \end{proof}

  \begin{lemma}[Round complexity]
  \label{lem:nd-round-complexity}
  Suppose every admissible call to $\textsc{Half}(U,\mathcal C,k)$
  takes at most $A(k,N)\ge1$ rounds. Then
  Algorithm~\ref{alg:nd-recursion} computes an MIS of $\bar{G}$ in
  $
  \widetilde O\!\left(k\log N+\log(N) \cdot A(k,N)\right)
  $
  rounds.
  \end{lemma}

  \begin{proof}
  Claim~1 in the proof of Theorem~\ref{thm:nd-recursion} bounds the
  depth by $\lceil\log_2k\rceil+1$, so there are $O(k)$ leaves.
  It also shows that a call at depth $j$ has
  $\log_2B\le2(\log N)/2^j$. Since there are at most $2^j$ calls at that
  depth, the sum of $\log_2B$ over those calls is at most $2\log N$.

  At an internal call, Lemma~\ref{lem:nd-refinement} costs
  $\widetilde O(k\log B)$ rounds, absorbing $\log^*N$ into the
  suppressed factors. Determining $U_1$ takes $O(k)$ additional rounds;
  the remaining local updates and neighborhood deletions take $O(1)$.
  Grouping the costs of the sequential recursive calls by depth, each
  level therefore costs $\widetilde O(k\log N)$. There are $O(\log k)$
  levels, so all internal calls cost $\widetilde O(k\log N)$.

  Each leaf constructs its partition in $O(k)$ rounds and performs
  $\lceil200(\log N)/k\rceil$ halvings. Including neighborhood deletions, its
  cost is $O(k+(\log N/k)A(k,N))$. Summing over $O(k)$ leaves gives
  $O(k^2+(\log N)A(k,N))$. Since $k\le \log N$ for sufficiently large $N$, we have
  $k^2\le k\log N$. The final completion takes $O(1)$ rounds, yielding the
  claimed bound.
  \end{proof}

  \begin{proof}[Proof of \Cref{lem:gg-interface}]
  Theorem~\ref{thm:nd-recursion} and
  Lemma~\ref{lem:nd-round-complexity} give the claimed correctness and
  round bound.
  \end{proof}

    \end{document}